\documentclass[12pt,a4paper]{article}
\usepackage[margin=2.5cm]{geometry}
\usepackage{graphicx,amsmath,amssymb,amsthm,booktabs,setspace,enumitem,listings,chngcntr}
\usepackage[numbers,sort&compress,square]{natbib}
\usepackage[hidelinks]{hyperref}
\DeclareMathOperator{\var}{var}
\DeclareMathOperator{\cov}{cov}
\DeclareMathOperator{\corr}{corr}
\newcommand{\dd}{\mathrm{d}}
\newcommand{\ind}{\mathbf{1}}
\newcommand{\Tint}{T_{\mathrm{int}}}
\newcommand{\Tfin}{T_{\mathrm{final}}}
\newcommand{\RPA}{\mathrm{RP}_{\mathrm{A}}}
\newcommand{\RPB}{\mathrm{RP}_{\mathrm{B}}}
\newcommand{\I}{\mathcal{I}}
\newcommand{\bR}{\boldsymbol{R}}
\newcommand{\bV}{\boldsymbol{V}}
\newcommand{\bZ}{\boldsymbol{Z}}
\newcommand{\bmu}{\boldsymbol{\mu}}
\newcommand{\coderepo}{\url{https://github.com/Lillyakasiken/rmst_multi_tau_gsd}}
\newtheorem{proposition}{Proposition}
\newtheorem{lemma}{Lemma}
\theoremstyle{remark}
\newtheorem{remark}{Remark}
\title{From design to analysis: the joint distribution of restricted mean survival time statistics across truncation times and analysis stages}
\author{Zhixuan Li\textsuperscript{1}, Jixian Wang\textsuperscript{2}, Anna Wiksten\textsuperscript{2}, Ekkehard Glimm\textsuperscript{3}}
\date{}

\begin{document}
\maketitle
{\let\thefootnote\relax
  \footnotetext{\textsuperscript{1}Department of Mathematical Modeling and Machine Learning, University of Zurich, Zurich, Switzerland}
  \footnotetext{\textsuperscript{2}Bristol Myers Squibb, Boudry, Switzerland}
  \footnotetext{\textsuperscript{3}Novartis Pharma AG, Basel, Switzerland}}

\begin{abstract}
\noindent
The restricted mean survival time (RMST) is increasingly used instead of the hazard ratio when proportional hazards are doubtful, but design tools for RMST-based trials are scarce, in particular for trials that test multiple RMSTs of different truncation times and/or with a group sequential design. 
We derive the asymptotic variance, covariance and correlation of Kaplan--Meier-based RMST estimators for piecewise exponential survival and arbitrary censoring. 
From them we obtain power and sample size for a fixed design, for a single-step Dunnett-type test at several truncation times, and for group sequential designs with staggered accrual. 
In the group sequential setting, the information fraction depends on the calendar time of the analysis and on the truncation time; it is neither a ratio of sample sizes nor a ratio of event counts. 
We derive the fraction, show that the interim and final statistics have independent increments at a fixed truncation time, give the joint distribution of the statistics at two truncation times and two analyses, and adapt hierarchical and Dunnett-type testing strategies to it, which can be extended to general group sequential design for testing multiple RMSTs at different truncation times. 
An analysis-stage construction based on Greenwood-type estimates keeps the type I error close to its nominal level when accrual differs from the design. 
The interim analysis has to be placed in calendar time and needs an adequate risk set at the longest truncation time; we give a rule for this. 
All calculations are either closed-form expressions, one-dimensional integrals or multivariate normal probabilities.  A case study of a progression-free-survival trial and simulation studies show close agreement between the calculated and simulated operating characteristics. 
R code is available in a public repository.
\medskip

\end{abstract}

%=====================================================================
\section{Introduction}\label{sec:intro}
The Cox proportional hazards model \cite{cox1972regression} is the standard tool for time-to-event analyses in drug development, and the hazard ratio (HR) has a simple interpretation when hazards are proportional. 
This assumption is often doubtful, for example when survival curves cross or when a treatment effect is delayed or wanes. 
The restricted mean survival time (RMST), i.e. the mean survival time up to a truncation time $\tau$, is a model-free alternative: the difference in RMST between two arms can be estimated and tested without assuming proportional hazards \cite{royston2013restricted,zhao2016restricted,tian2018efficiency,tian2020empirical}. 
It can be estimated with a flexible parametric model \cite{royston2013restricted} or nonparametrically from the Kaplan--Meier (KM) curve. 
We consider the nonparametric estimator, which is the one mostly used in confirmatory trials because it does not need a model.

The choice of $\tau$ is the main practical difficulty. 

In confirmatory trials, $\tau$ should ideally be fixed in advance and chosen for clinical relevance. The trial design should then ensure sufficient follow-up in both treatment arms to estimate RMST at this time point. Although data-dependent choices of $\tau$ have been studied theoretically, such choices are less attractive in a registration setting because they make the target effect depend on the realized follow-up. Alternative approaches consider several pre-specified truncation times and adjust for multiplicity.

Related approaches treat RMST as a function of $\tau$ \cite{zhao2016restricted,claggett2018quantifying,horiguchi2023assessing,gu2023omnibus} or model it by regression \cite{zhong2022restricted,bai2023semiparametric}.

For trial design, power and sample size of RMST tests can be obtained by simulation, which is slow when many scenarios have to be compared. 
Analytical results exist for fixed designs \cite{hattori2022sample} and for group sequential designs at one truncation time. 
Murray and Tsiatis \cite{murray1999sequential} showed that RMST differences computed sequentially at a fixed truncation time have independent increments. 
Lu and Tian \cite{lu2021statistical} obtain the covariance of repeated RMST estimates by simulation, and Li et al.\ \cite{li2025group} give simulation-free designs in which the truncation time is either the same at every look or increases with the calendar time of the look. 
We are not aware of closed-form design calculations that combine several truncation times with interim analyses under staggered accrual. 
This is the setting of this paper.

For sample size calculation, we assume piecewise exponential (PE) event times. 
Our contributions are:
\begin{itemize}[nosep]
    \item closed-form and one-dimensional-integral expressions for the variance, covariance and correlation of KM-based RMST estimators under PE event times and arbitrary censoring, and from them power and sample size for a fixed design;
    \item the joint distribution of the RMST statistics at several truncation times, which gives a Dunnett-type test without resampling;
    \item for group sequential designs with staggered accrual, the information fraction, the joint distribution of the statistics across two truncation times and two analyses, which can be easily extended to general group sequential design for testing multiple RMSTs at different truncation times, hierarchical and Dunnett-type testing strategies, an analysis-stage construction based on estimated quantities, and a rule for the calendar time of the interim analysis;
    \item a case study and simulation studies that compare the calculated operating characteristics with those of the corresponding nonparametric analysis.
\end{itemize}
Sections~\ref{sec:notation}--\ref{sec:fixed} cover fixed designs and several truncation times, and Section~\ref{sec:gsd} the group sequential extension. 
Sections~\ref{sec:case} and~\ref{sec:sim} contain a case study and simulations, and Section~\ref{sec:concl} concludes. 
Proofs, further results and the R code are described in the appendices.

%=====================================================================
\section{Notation and asymptotic results}\label{sec:notation}
Let $Y_i$ and $C_i$ be the event time and censoring time of patient $i$. 
The event time has survival function $S$, hazard $\lambda$ and cumulative hazard $\Lambda$, and the censoring time has survival function $G$. 
We observe $X_i=\min(Y_i,C_i)$ and $\Delta_i=\ind(Y_i\le C_i)$, and assume that $C_i$ is independent of $Y_i$ within each arm. 
The RMST at truncation time $\tau$ is
\begin{equation}
    \theta(\tau)=\int_0^{\tau}S(u)\,\dd u .
    \label{eq:theta}
\end{equation}
It is estimated by $\hat\theta(\tau)=\int_0^\tau\hat S(u)\,\dd u$, where $\hat S$ is the KM estimator. 
If $P(X_i>\tau)>0$, then \cite{tian2020empirical,hattori2022sample}
\begin{equation}
    \sqrt n\{\hat\theta(\tau)-\theta(\tau)\}\xrightarrow{d}N\{0,\sigma^2(\tau)\},
    \label{eq:clt}
\end{equation}
\begin{equation}
    \sigma^2(\tau)=\int_0^{\tau}\frac{q(w,\tau)^2}{S(w)G(w)}\,\dd\Lambda(w),\qquad q(w,\tau)=\int_w^{\tau}S(u)\,\dd u .
    \label{eq:sigma}
\end{equation}
Thus $\var\{\hat\theta(\tau)\}\approx\sigma^2(\tau)/n$. 
The product $S(w)G(w)$ is the probability of being at risk at $w$. 
Equation~\eqref{eq:sigma} holds for any censoring distribution, so accrual and dropout enter only through $G$.

For two arms, active ($a$) and control ($c$), with sample sizes $n_a$ and $n_c$, let $\delta(\tau)=\theta_a(\tau)-\theta_c(\tau)$ and $\hat\delta(\tau)=\hat\theta_a(\tau)-\hat\theta_c(\tau)$. 
Because the arms are independent,
\begin{equation}
    V(\tau)\equiv\var\{\hat\delta(\tau)\}\approx\frac{\sigma_a^2(\tau)}{n_a}+\frac{\sigma_c^2(\tau)}{n_c}.
    \label{eq:Vtau}
\end{equation}
We test $H_0:\delta(\tau)\le 0$ against $H_1:\delta(\tau)>0$ with $Z(\tau)=\hat\delta(\tau)/\sqrt{\hat V(\tau)}$, where $\hat V(\tau)$ replaces $V(\tau)$ by a consistent estimate. 
Throughout, $\alpha$ is the one-sided level (typically $0.025$), $z_p=\Phi^{-1}(p)$, and $H_0$ is rejected if $Z(\tau)>z_{1-\alpha}$. 
A two-sided test at level $2\alpha$ uses the same critical value and the statistic $|Z(\tau)|$. 
The power against an alternative with $\delta(\tau)>0$ is
\begin{equation}
    \mathrm{Pow}(\tau)=1-\Phi\!\left(z_{1-\alpha}-\frac{\delta(\tau)}{\sqrt{V(\tau)}}\right).
    \label{eq:power}
\end{equation}
For the two-sided test the lower-tail term $\Phi\{-z_{1-\alpha}-\delta(\tau)/\sqrt{V(\tau)}\}$ is added; it is negligible for realistic effects. 
Power calculation therefore requires $\theta_r(\tau)$ and $\sigma_r^2(\tau)$ for each arm $r=a,c$. The next section calculates the power for events that are piecewise exponentially distributed.

%=====================================================================
\section{Fixed designs for testing one or multiple RMSTs}\label{sec:fixed}
\subsection{Testing one RMST}
\subsubsection{Variance estimation}
We first consider testing one RMST of truncation time $\tau$ and derive the variance of its KM estimator.  In one arm, let the constant hazard of piece $k$ be $\lambda_k$ where piece $k$ is the time interval $(t_{k-1},t_k]$, $k=1,\dots,K$, with $0=t_0<t_1<\dots<t_K=\tau$. 
Let $\ell_k=t_k-t_{k-1}$ and $M_k=\exp(-\sum_{l\le k}\lambda_l\ell_l)$ with $M_0=1$, so that $S(t)=M_{k-1}\exp\{-\lambda_k(t-t_{k-1})\}$ on $(t_{k-1},t_k]$ and $S(t_k)=M_k$. 
Then
\begin{equation}
    \theta(\tau)=\sum_{k=1}^{K}\frac{M_{k-1}\{1-\exp(-\lambda_k\ell_k)\}}{\lambda_k}.
    \label{eq:thetaK}
\end{equation}
For $w\in(t_{k-1},t_k]$,
\begin{equation}
    q(w,\tau)=\frac{S(w)-M_k}{\lambda_k}+B_k,\qquad B_k=\sum_{j=k+1}^{K}\frac{M_{j-1}\{1-\exp(-\lambda_j\ell_j)\}}{\lambda_j},
    \label{eq:qK}
\end{equation}
with $B_K=0$. 
Inserting this into \eqref{eq:sigma} gives
\begin{equation}
    \sigma^2(\tau)=\sum_{k=1}^{K}\lambda_k\int_{t_{k-1}}^{t_k}\frac{q(w,\tau)^2}{S(w)G(w)}\,\dd w .
    \label{eq:sigmaK}
\end{equation}
With exponential dropout, $G(w)=e^{-\eta w}$, the integrand is a sum of exponential functions and the integral is available in closed form. 
For any other $G$, such as the accrual-induced censoring distribution of Section~\ref{sec:gsd}, \eqref{eq:sigmaK} remains valid and the integral is evaluated numerically over the pieces, adding any breakpoints of $G$ to the grid. 
The two-piece case is written out in Appendix~\ref{app:two}. 
Applying \eqref{eq:thetaK} and \eqref{eq:sigmaK} to both arms gives $\delta_r(\tau)$ and $V_r(\tau)$, $r=a,c$. Plugging these into \eqref{eq:power} gives the power for fixed sample sizes $n_a$ and $n_c$.

\subsubsection{Sample size and allocation}\label{sec:ssize}
Because $\sigma_a^2(\tau)$ and $\sigma_c^2(\tau)$ do not depend on the sample size, \eqref{eq:power} can be inverted directly. 
For allocation $n_a=\kappa n_c$ and power $1-\beta$, inversion of equation \eqref{eq:power} gives
\begin{equation}
    n_c=\frac{(z_{1-\alpha}+z_{1-\beta})^2\{\sigma_a^2(\tau)/\kappa+\sigma_c^2(\tau)\}}{\delta(\tau)^2},\qquad n_a=\kappa n_c,
    \label{eq:ssize}
\end{equation}
rounded up. 
In terms of the total sample size $N=n_a+n_c$ and the randomization probability $\pi=n_a/N$, $V(\tau)=N^{-1}\{\sigma_a^2(\tau)/\pi+\sigma_c^2(\tau)/(1-\pi)\}$. 
This reduces to $\sigma^2(\tau)/\{N\pi(1-\pi)\}$ only when both arms share the same $\sigma^2(\tau)$, for example under the null hypothesis of identical survival distributions \cite{hattori2022sample}. 
Equation~\eqref{eq:ssize} is the PE-model version of the fixed-design sample size formula of Li et al.\ \cite{li2025group}. 
The sample size depends on $\delta(\tau)$ and $\sigma^2(\tau)$ and not on an event count. 
With exponential dropout it needs no timing input. 
Under staggered entry the censoring distribution, and hence $\sigma^2(\tau)$, depends on the calendar time of the analysis, so that sample size and analysis time interact (Section~\ref{sec:gsdssize}).

%=====================================================================
\subsection{Testing multiple RMSTs}\label{sec:multitau}
Often it is difficult to predetermine a single truncation time  in advance to capture the treatment effect. 
Testing multiple RMSTs $\delta(\tau_k)$ at $J$ pre-specified times $\tau_1<\dots<\tau_J$ addresses this without making the estimand data dependent.  
Horiguchi et al.\ \cite{horiguchi2018flexible} test $H_0:\cap_k\{\delta(\tau_k)=0\}$ with $\max_k Z(\tau_k)$, whose null distribution they approximate by perturbation resampling. 
We derive the joint asymptotic distribution of the statistics analytically.

\subsubsection{Covariance and correlation}
The asymptotic covariance of the KM estimator at times $u$ and $v$ is
\[
    n\cov\{\hat S(u),\hat S(v)\}=S(u)S(v)\int_0^{u\wedge v}\frac{\dd\Lambda(w)}{S(w)G(w)} .
\]
For $j < k$, 
integrating over $u\in[0,\tau_j]$ and $v\in[0,\tau_k]$ and exchanging the order of integration using Fubini's theorem gives
\begin{equation}
\begin{aligned}
    n\cov\{\hat\theta(\tau_j),\hat\theta(\tau_k)\}&\to\int_0^{\tau_j}\!\int_0^{\tau_k}S(u)S(v)\int_0^{u\wedge v}\frac{\dd\Lambda(w)}{S(w)G(w)}\,\dd v\,\dd u\\
    &=\int_0^{\tau_j}\frac{q(w,\tau_j)\,q(w,\tau_k)}{S(w)G(w)}\,\dd\Lambda(w)\equiv\gamma(\tau_j,\tau_k),
\end{aligned}
\label{eq:gamma}
\end{equation}
and $\gamma(\tau,\tau)=\sigma^2(\tau)$. 
Under the PE model, $q(w,\tau)$ is given by \eqref{eq:qK}. 
For the RMST difference,
\begin{equation}
    V(\tau_j,\tau_k)\equiv\cov\{\hat\delta(\tau_j),\hat\delta(\tau_k)\}\approx\frac{\gamma_a(\tau_j,\tau_k)}{n_a}+\frac{\gamma_c(\tau_j,\tau_k)}{n_c},
    \label{eq:Vjk}
\end{equation}
hence, the correlation of the two estimates is
\begin{equation}
    \rho_{jk}=\frac{V(\tau_j,\tau_k)}{\sqrt{V(\tau_j,\tau_j)V(\tau_k,\tau_k)}} .
    \label{eq:rho}
\end{equation}
For $w<\tau_j$ we have $q(w,\tau_k)=q(w,\tau_j)+\int_{\tau_j}^{\tau_k}S(u)\,\dd u>q(w,\tau_j)$, so $\gamma(\tau_j,\tau_k)>\gamma(\tau_j,\tau_j)>0$. 
Hence $\rho_{jk}>\sqrt{V(\tau_j,\tau_j)/V(\tau_k,\tau_k)}>0$: the correlation is positive. It cannot be obtained from the two marginal variances alone. 
Because the correlations are positive, procedures that rely on positive dependence, such as the Hochberg procedure \cite{hochberg1988sharper}, are applicable, as well as Dunnett-type tests that use the actual correlations.

\subsubsection{Dunnett-type test}

Let $\bZ=\{Z(\tau_1),\dots,Z(\tau_J)\}$. 
Asymptotically $\bZ\sim N(\bmu,\bR)$ with $\mu_k=\delta(\tau_k)/\sqrt{V(\tau_k,\tau_k)}$ and $\bR=(\rho_{jk})$. 
Let $\bR_0$ be the correlation matrix when both arms have the control distribution. 
The single-step Dunnett-type test \cite{dunnett1955multiple} rejects $H_{0k}:\delta(\tau_k)\le0$ if $Z(\tau_k)>b$, where $b$ solves $P_0\{\max_kZ(\tau_k)>b\}=\alpha$ under $N(\mathbf 0,\bR_0)$. 
The test controls the familywise error rate in the strong sense. 
Its power to reject at least one false hypothesis (disjunctive power) is $P\{\max_kZ(\tau_k)>b\}$ under $N(\bmu,\bR)$. 
Both $b$ and the power are multivariate normal probabilities, available in the R package \texttt{mvtnorm} \cite{genz2009computation}. 
Section~\ref{sec:gsdest} gives Greenwood-type estimates of $\bR$ for use at the analysis stage.

%=====================================================================
\section{Group sequential designs}\label{sec:gsd}
We now consider a trial with group sequential design with multiple interim looks. For simplicity, we focus on the design with an interim and a final analysis at calendar times $T_1=\Tint$ and $T_2=\Tfin$.  The approach with multiple interim looks follows the same route, but the formulae are lengthy, hence are omitted here.

The group sequential construction itself does not require a piecewise-exponential survival model. At an analysis, RMST differences and their covariance matrix are estimated nonparametrically from the observed data. The PE model is used for design purposes, when the risk sets and hence the information expected to be available at the planned analyses must be anticipated before data are observed. At an interim analysis, where part of the data is available, but the complete data for the final analysis is not available, these two tasks meet. We therefore first develop the general group sequential distributional results in Sections~\ref{sec:gsd1} and~\ref{sec:gsd2}, then discuss their implementation using the observed interim data in Section~\ref{sec:gsdest}, and finally return to planning under the piecewise-exponential assumptions in Section~\ref{sec:gsdssize}.

\subsection{Group sequential test for one RMST}\label{sec:gsd1}
We assume that patients enroll uniformly over the study period $(0,A)$ and drop out independently at rate $\eta$. Our goal is to test one hypothesis $H_0: \delta(\tau)=0$ at multiple interim looks. 
In the analysis at look $l$ all data accrued up to $T_l$ are used. 
A patient who entered at calendar time $e$ has been followed for $T_l-e$ time units and, if still event-free, is censored administratively at that time. 
Patients with $T_l-e<\tau$ are therefore censored inside $[0,\tau]$ at the interim but not at the final analysis. 
The interim data are  coarsened final data, not a subsample, so neither the number of patients nor the number of events alone are sufficient to measure information at the interim. 
Two things must be settled: whether the increments are independent, and how the information fraction is computed.

\subsubsection{Independent increments}
Let $\hat\delta_l(\tau)$ be the KM-based estimate at analysis $l$. 
The KM estimator is the nonparametric maximum likelihood estimator and is efficient for $\delta(\tau)$, and sequentially computed efficient estimators of a fixed parameter have asymptotically independent increments \cite{scharfstein1997semiparametric,murray1999sequential,tsiatis2025independent}. 
Applying this to each arm and adding the two independent arms gives the following:
\begin{equation}
    \cov\{\hat\delta_1(\tau),\hat\delta_2(\tau)\}=\var\{\hat\delta_2(\tau)\},\qquad \var\{\hat\delta_2(\tau)\}<\var\{\hat\delta_1(\tau)\}.
    \label{eq:indinc}
\end{equation}
Using all accrued data at a fixed $\tau$ does not affect this property. 
It fails only if $\tau$ changes with the look.

\subsubsection{Information fraction under staggered accrual}\label{sec:infofraction}
Let $V_l(\tau)=\var\{\hat\delta_l(\tau)\}$ and $Z_l(\tau)=\hat\delta_l(\tau)/\sqrt{\hat V_l(\tau)}$. 
The one-sided test of $H_0:\delta(\tau)\le0$ rejects at look $l$ if $Z_l(\tau)>u_l$. 
The information about $\delta(\tau)$ at calendar time $T$ is $\I(\tau;T)=1/V(\tau;T)$, and the information fraction at the interim is
\begin{equation}
    f(\tau)=\frac{\I(\tau;T_1)}{\I(\tau;T_2)}=\frac{V_2(\tau)}{V_1(\tau)},\qquad
    V_l(\tau)=\frac{\sigma_a^2(\tau;T_l)+\sigma_c^2(\tau;T_l)}{n}.
    \label{eq:finfo}
\end{equation}
Here $n$ is the planned size per arm, and $\sigma_r^2(\tau;T)$ is \eqref{eq:sigma} with the censoring survival function $G_T$ of analysis time $T$. 
Under \eqref{eq:indinc}, $\corr\{Z_1(\tau),Z_2(\tau)\}=\sqrt{f(\tau)}$. 
The quantity $f$ is a ratio of variances rather than a ratio of sample sizes or of event counts.

A patient who enters at $e\sim U(0,A)$ has potential administrative follow-up $T-e$. 
With independent dropout $\mathrm{Exp}(\eta)$, the censoring survival function at analysis time $T$ is
\begin{equation}
    G_T(t)=\omega_T(t)\,e^{-\eta t},\qquad \omega_T(t)=\min\{\max((T-t)/A,0),1\}.
    \label{eq:Gaccrual}
\end{equation}
The factor $\omega_T(t)$ is the fraction of the planned cohort that has been on study for at least $t$ time units at calendar time $T$. 
This setting covers patients not yet enrolled and patients enrolled but followed for less than $t$, so the interim sample size need not be tracked separately. 
Equation~\eqref{eq:Gaccrual} is the uniform-accrual case of the at-risk function in Li et al.\ \cite{li2025group}, whose formulation allows an arbitrary accrual distribution. 
Because $\omega_T$ is piecewise linear, \eqref{eq:Gaccrual} changes the computation of \eqref{eq:sigmaK} only by adding the breakpoints $\{T-A,T\}\cap[0,\tau]$ to the integration grid. 
Substituting $G_{T_1}$ and $G_{T_2}$ into \eqref{eq:finfo} gives $f(\tau)$ without simulation. 
It is bounded on both sides.

\begin{proposition}\label{prop:f}
Let accrual be uniform on $(0,A)$ with dropout independent of entry, let the interim be at $T_1>\tau$, and let the final analysis be at $T_2\ge A+\tau$. Then
\begin{equation}
    \min\Bigl\{\frac{(T_1-\tau)}{A},1\Bigr\}\;\le\;f(\tau)\;\le\;\min\Bigl\{\frac{T_1}{A},1\Bigr\}.
    \label{eq:fbounds}
\end{equation}
\end{proposition}
\noindent The proof is in Appendix~\ref{app:proofs}. 
The lower bound is the share of the cohort enrolled before $T_1-\tau$, whose records on $[0,\tau]$ are complete at the interim. 
The upper bound is the share enrolled by $T_1$. 
The bounds are far apart, so counts of patients and events at the interim determine $f$ only loosely. 
In the simulations of Section~\ref{sec:sim} ($A=72$, $T_1=54$) the bounds are $(0.583,0.750)$ for $\tau=12$, $(0.417,0.750)$ for $\tau=24$ and $(0.250,0.750)$ for $\tau=36$, and the computed values of $f$ are $0.697$--$0.706$, $0.639$--$0.681$ and $0.609$--$0.650$. 
They lie closer to the upper bound because most of the missing information comes from patients who have not yet enrolled and less from the truncated follow-up of enrolled patients.

Boundaries follow from an error spending function $\alpha(f)$. 
For illustration we use the classical two-look O'Brien--Fleming boundary \cite{obrien1979multiple}, $u_1=u_2/\sqrt f$, with $u_2$ chosen so that the overall one-sided error is $\alpha$, that is $\alpha_1+P(Z_1\le u_1,Z_2>u_2)=\alpha$ with $\alpha_1=1-\Phi(u_1)$ and $\corr(Z_1,Z_2)=\sqrt f$. 
This boundary spends $\alpha_1(f)$ at the interim, increasing from $0$ to $\alpha$ as $f$ goes from $0$ to $1$. 
It differs from the Lan--DeMets O'Brien--Fleming-type spending function \cite{landemets1983discrete}, which spends less at the interim. 
We consider efficacy boundaries only. 
Since $\tau$ is fixed, information increases across looks, and $\beta$-spending for futility could be added in the standard way.

\begin{remark}[Available follow-up]\label{rem:followup}
For a truncation time $\tau$, a calendar interim analysis is informative only if it occurs after some patients have had the opportunity to reach follow-up $\tau$, but before the information for that $\tau$ has saturated. In the simple setting with accrual over $[0,A]$, this corresponds roughly to calendar times between $\tau$ and $A+\tau$.
\end{remark}

\begin{remark}[Event-driven interims]\label{rem:events}
Unlike log-rank information, RMST information is not determined by the total number of events. For RMST at $\tau$, events after patient time $\tau$ are irrelevant, and an event-driven interim may occur before enough patients have follow-up to $\tau$. A practical design should therefore combine any event or information trigger with a follow-up maturity condition, such as requiring the planned event count and sufficient opportunity for patients to reach $\tau$, whichever occurs last.
\end{remark}

Two further remarks, on arm-specific versus pooled variances and on a PE-based estimator, are in Appendix~\ref{app:remarks}.

\subsection{Group sequential test for two RMSTs }\label{sec:gsd2}
For testing one RMST, its differences between interim and final looks computed sequentially have independent increments \cite{murray1999sequential}, so canonical group sequential theory applies \cite{jennison1999group}. 
This fails when $\tau$ changes from look to look. 
Li et al.\ \cite{li2025group} treat both cases and, for an increasing $\tau$, compute boundaries from the full correlation matrix of the statistics. 
In contrast, we consider fixed truncation times $\tau_1<\tau_2<\ldots$. At each analysis, RMST differences at both truncation times are estimated using all follow-up available at that calendar time. Consequently, at the interim analysis some patients may have been followed beyond $\tau_1$ but not beyond $\tau_2$. Rather than discarding these patients from the interim analysis of $\tau_2$, we use their observed follow-up in the Kaplan--Meier based RMST estimator. With several fixed truncation times, the statistics are also correlated across truncation times because they are based on the same event and censoring processes. Therefore, the operating characteristics of the design are determined by the joint null distribution of all test statistics, rather than by separate univariate group sequential distributions. 

Boundaries and power follow from the joint distribution of all statistics, derived in Sections~\ref{sec:gsd1} and~\ref{sec:gsd2}.

For simplicity we test RMSTs of two truncation times $\tau_1<\tau_2$. The extension to more than two RMSTs or multiple interim looks is straightforward. 
Testing $\delta(\tau_1)$ and $\delta(\tau_2)$ at both looks uses the vector $\bZ=\{Z_1(\tau_1),Z_2(\tau_1),Z_1(\tau_2),Z_2(\tau_2)\}$. 
Let
\[
    V_l(\tau_j,\tau_k)=\cov\{\hat\delta_l(\tau_j),\hat\delta_l(\tau_k)\}=\frac{\gamma_a(\tau_j,\tau_k;T_l)+\gamma_c(\tau_j,\tau_k;T_l)}{n},\qquad V_l(\tau_k)=V_l(\tau_k,\tau_k),
\]
where $\gamma$ is \eqref{eq:gamma} evaluated under $G_{T_l}$.

\begin{lemma}\label{lem:cross}
For $l\le m$ and any $j,k$, asymptotically $\cov\{\hat\delta_l(\tau_j),\hat\delta_m(\tau_k)\}=V_m(\tau_j,\tau_k)$.
\end{lemma}
\noindent
For $j=k$ this is \eqref{eq:indinc}; the proof for $j\ne k$ is in Appendix~\ref{app:proofs}. 
With $f_k=f(\tau_k)$ and $\rho_l=V_l(\tau_1,\tau_2)/\{V_l(\tau_1)V_l(\tau_2)\}^{1/2}$ for the cross-$\tau$ correlation at look $l$, Lemma~\ref{lem:cross} gives
\begin{equation}
   \bZ\sim N(\bmu,\bR),\qquad
   \bR=\begin{pmatrix}
 1 & \sqrt{f_1} & \rho_1  & \sqrt{f_1}\rho_2 \\
 \sqrt{f_1} & 1 & \sqrt{f_2}\rho_2& \rho_2\\
 \rho_1 & \sqrt{f_2}\rho_2 & 1 &\sqrt{f_2}\\
 \sqrt{f_1}\rho_2&  \rho_2    &\sqrt{f_2} & 1
\end{pmatrix},
\label{eq:Zdist}
\end{equation}
\[
\bmu=\left(\frac{\delta(\tau_1)}{\sqrt{V_1(\tau_1)}},\ \frac{\delta(\tau_1)}{\sqrt{V_2(\tau_1)}},\ \frac{\delta(\tau_2)}{\sqrt{V_1(\tau_2)}},\ \frac{\delta(\tau_2)}{\sqrt{V_2(\tau_2)}}\right)^{\top}.
\]
The variances $V_l(\tau_k)$ already contain the sample size, so $\bmu$ has no separate $\sqrt n$ factor. 
The entries $\sqrt{f_k}$ link the two looks for the same hypothesis, the entries $\rho_l$ link the two truncation times within a look, and the mixed entries are products. 
For example, by Lemma~\ref{lem:cross}, $\corr\{Z_1(\tau_1),Z_2(\tau_2)\}=V_2(\tau_1,\tau_2)/\{V_1(\tau_1)V_2(\tau_2)\}^{1/2}=\rho_2\{V_2(\tau_1)/V_1(\tau_1)\}^{1/2}=\sqrt{f_1}\rho_2$. 
The mixed entries carry the final correlation $\rho_2$, whereas the two interim statistics carry $\rho_1$, which independent increments leave unconstrained. 
This structure is available only because $\tau$ is fixed within each hypothesis. If $\tau$ moved with the look, all six correlations would have to be computed directly.

The following four properties of \eqref{eq:Zdist} matter for design.
\begin{enumerate}[nosep]
    \item $f_2<f_1$. Information about $(\tau_1,\tau_2]$ accumulates only after patients have been followed that long, so at a common interim the longer truncation time has accumulated the smaller share of its final information. The lower bound in \eqref{eq:fbounds} decreases in $\tau$ while the upper bound does not depend on $\tau$. Appendix~\ref{app:proofs} proves $f_2\le f_1$ for each arm; for the combined statistic it held in every scenario we computed. No closed-form relation $f_2=g(f_1)$ exists, so each fraction is evaluated at its own $\tau$.
    \item $\rho_1<\rho_2$ under staggered accrual. For $T_2\ge A+\tau_2$ we have $G_{T_1}=\omega_{T_1}G_{T_2}$, so the factor $1/\omega_{T_1}(t)$ in the integrands increases with $t$. This factor inflates $V_1(\tau_2)$ more than $V_1(\tau_1,\tau_2)$, because the integral of $V_1(\tau_2)$ extends over $(\tau_1,\tau_2]$, whereas that of $V_1(\tau_1,\tau_2)$ stops at $\tau_1$. The correlations coincide if $\omega_{T_1}$ is constant on $[0,\tau_2]$, that is, if $T_1\ge A+\tau_2$. Appendix~\ref{app:rho} gives both correlations in closed form and proves $\rho_1<\rho_2$ for $A+\tau_1\le T_1<A+\tau_2$. For $\tau_2<T_1<A+\tau_1$, the ordering held in every scenario we computed. In the simulation scenarios of Section~\ref{sec:sim}, $\rho_1$ is $0.011$--$0.030$ below $\rho_2$. The gap is small, and replacing $\rho_1$ by $\rho_2$ changes power very little (see \emph{One correlation instead of two} below).
    \item The two effect sizes are linked. In each arm $\theta(\tau_2)=\theta(\tau_1)+\int_{\tau_1}^{\tau_2}S(u)\,\dd u$, so
    \begin{equation}
        \delta(\tau_2)=\delta(\tau_1)+\int_{\tau_1}^{\tau_2}\{S_a(u)-S_c(u)\}\,\dd u ,
        \label{eq:deltalink}
    \end{equation}
    with both terms given by \eqref{eq:thetaK}. A design at two truncation times therefore specifies one survival model and not two effect sizes.

\item Remark \ref{rem:events} applies here too to both $\tau_1$ and $\tau_2$.
\end{enumerate}

Error spending proceeds hypothesis by hypothesis. 
Each of $\delta(\tau_1)$ and $\delta(\tau_2)$ can have its own spending function applied to its own information fraction. In this work, we use the O'Brien--Fleming boundary for both and write $u_{lk}$ for the boundary of $Z_l(\tau_k)$.  Other error spending functions can also be implemented. 
Let $H_{01}:\delta(\tau_1)\le0$ be the primary and $H_{02}:\delta(\tau_2)\le0$ the secondary hypothesis, as when PFS is primary. 
We adapt two strategies of Glimm et al.\ \cite{glimm2010hierarchical}.
\begin{description}[leftmargin=1.2em,nosep]
    \item[Strategy A (stage-wise hierarchical).] At the interim, test $H_{01}$ first. If $Z_1(\tau_1)>u_{11}$, reject $H_{01}$, stop the trial, and reject $H_{02}$ too if $Z_1(\tau_2)>u_{12}$. Otherwise continue, and at the final analysis reject $H_{01}$ if $Z_2(\tau_1)>u_{21}$ and then $H_{02}$ if $Z_2(\tau_2)>u_{22}$. The probability of rejecting $H_{02}$ is
    \begin{equation}\label{eq:str_A}
        \begin{split}
        \RPA(H_{02})={}&P\{Z_1(\tau_1)>u_{11},Z_1(\tau_2)>u_{12}\}\\
        &+P\{Z_1(\tau_1)\le u_{11},Z_2(\tau_1)>u_{21},Z_2(\tau_2)>u_{22}\}.
        \end{split}
    \end{equation}
    \item[Strategy B (overall hierarchical).] As A, except that the trial does not stop when the interim rejects $H_{01}$ but not $H_{02}$; $H_{02}$ is then tested again at the final analysis against $u_{22}$. Then
    \begin{equation}\label{eq:str_B}
        \begin{split}
        \RPB(H_{02})={}&\RPA(H_{02})\\
        &+P\{Z_1(\tau_1)>u_{11},Z_1(\tau_2)\le u_{12},Z_2(\tau_2)>u_{22}\}.
        \end{split}
    \end{equation}
\end{description}
The terms in both sums are probabilities of mutually exclusive events, and each is a multivariate normal probability under \eqref{eq:Zdist}.

When $\delta(\tau_1)$ and $\delta(\tau_2)$ are considered equally important primary endpoints, the two can be symmetrically tested by a single-step group sequential Dunnett test. 
It rejects $H_{0k}$ at look $l$ if $Z_l(\tau_k)>b_l$, and hence $H_{01}\cap H_{02}$ if $\max_kZ_l(\tau_k)>b_l$. 
The interim boundary $b_1$ is calculated from the interim block of \eqref{eq:Zdist}, a bivariate normal with correlation $\rho_1$, so that $P_0\{\max_kZ_1(\tau_k)>b_1\}=\alpha_1(f_1)$. 
Because $f_1\ne f_2$, the amount spent at the interim has to be tied to one fraction, and we use that of $\tau_1$. 
The final boundary $b_2$ exhausts $\alpha$ under the four-dimensional null distribution. 

Because each $H_{0k}$ is tested with the boundaries of the intersection test, the test is conservative for the individual hypotheses. 
In a closed (step-down) test, each $H_{0k}$ could instead be tested with its own level-$\alpha$ boundaries once $H_{01}\cap H_{02}$ is rejected. This increases the probability of rejecting both hypotheses, but not that of rejecting at least one. In either way, the disjunctive power is one minus the orthant probability of \eqref{eq:Zdist}.

The Dunnett test is used here for the case in which the two truncation times are placed on equal footing. Other multiplicity strategies are possible. For example, the type-I error may be allocated unequally between the two hypotheses, or the hypotheses may be tested hierarchically. These alternatives use the same joint distribution \eqref{eq:Zdist}, but with different rejection regions and boundary calculations.

\paragraph{One correlation instead of two.}
The matrix \eqref{eq:Zdist} needs $\rho_1$, which depends on $T_1$ and, under the PE model, involves exponential integrals (Appendix~\ref{app:rho}). 
A simpler working matrix uses the final correlation $\rho_2$ in all four cross-$\tau$ entries, that is, it sets $\rho_1:=\rho_2$. 
Under dropout alone, $\rho_2$ equals the fixed-design correlation \eqref{eq:rho}. It has an elementary closed form, does not depend on $T_1$, and is already used by the single-step Dunnett test of Section~\ref{sec:multitau}. 

This simplification affects the hierarchical procedures and the Dunnett test with multiple primary endpoints differently. 
In hierarchical strategies A and B, $\rho$ is not used to calculate critical values. Hence, the "cross-correlations" $\rho_1, \rho_2$ only affect the calculated rejection probabilities. 
The group sequential Dunnett test, on the contrary, uses $\rho$ in the calculation of critical values. 
The larger interim correlation lowers $b_1$, so the interim spends slightly more than $\alpha_1(f_1)$. 
The working matrix is a valid correlation matrix only if $\bV_1-\bV_2$ remains positive semidefinite when both matrices have correlation $\rho_2$, that is, if
\begin{equation}
    \rho_2\le\frac{\{(1-f_1)(1-f_2)\}^{1/2}}{1-(f_1f_2)^{1/2}} .
    \label{eq:onerhovalid}
\end{equation}
This bound is equal to one when $f_1=f_2$ and stays close to one while both fractions are moderate. 
However, it falls quickly, once $f_1$ approaches one with $f_2<f_1$, as it does when the interim lies after the end of accrual. 

In our examples, \eqref{eq:onerhovalid} holds for every interim during the accrual and fails shortly after the accrual ends. 
For interim looks during accrual, the working matrix changes power very little. 
In the group sequential Dunnett test, power changes by at most $0.0005$, and the family error rate increases from $0.0250$ to at most $0.0252$ (Appendix~\ref{app:onerho} and Figures~\ref{fig:onerho1}--\ref{fig:onerho2}). 

For strategies A and B, the calculated power changes by at most $0.008$ across the $60$ scenarios of Study~3 in Section~\ref{sec:sim} (Appendix~\ref{app:onerho}). 
The largest changes are for strategy A, which tests $H_{02}$ at the interim only jointly with $H_{01}$. 
For an interim during accrual, the working matrix can therefore replace the exact one. 
For a later interim, or when the calculated rejection probability of strategy A is needed to the second decimal, we recommend the exact $\rho_1$.

\subsection{Estimation at the analysis stage}\label{sec:gsdest}
The quantities above are design-stage quantities, computed from the assumed PE and censoring distributions. 
The analysis uses the same joint normal structure with estimated components. 
The theoretical variances  $\sigma^2(\tau)$ in \eqref{eq:sigma} and covariances $\gamma$ in \eqref{eq:gamma} are 
estimated by replacing the integrals by sums over observed event times, as Greenwood's formula does for the KM variance. 
In one arm, let $x_1<x_2<\dots$ be the different events times, $d_s$ the number of events at $x_s$, $r_s$ the number at risk just before $x_s$, and $\hat q(x_s,\tau)=\int_{x_s}^{\tau}\hat S(u)\,\dd u$. 
For $\tau_j\le\tau_k$,
\begin{equation}
    \widehat{\cov}\{\hat\theta(\tau_j),\hat\theta(\tau_k)\}=\sum_{x_s<\tau_j}\hat q(x_s,\tau_j)\,\hat q(x_s,\tau_k)\,\frac{d_s}{r_s(r_s-d_s)},
    \label{eq:greenwood}
\end{equation}
because $d_s/r_s$ estimates $\dd\Lambda(x_s)$ and $(r_s-d_s)/n$ estimates $S(x_s)G(x_s)$ just after $x_s$. 
For $\tau_j=\tau_k$ this is the usual RMST variance estimator. 
The sum of the arms gives $\hat V_l(\tau_j,\tau_k)$ and $\hat\rho_l$, calculated from the risk sets of the analysis $l$. 
The information fraction is estimated by $\hat f_k=\hat V_2(\tau_k)/\hat V_1(\tau_k)$.

At the interim, the final-analysis quantities have not yet been observed. 
Projected values $\hat V_2^{*}$ replace them. These are from the design assumptions, that is, \eqref{eq:gamma} with the PE parameters and $G_{T_2}$. 
The working covariance matrix of $\{\hat\delta_1(\tau_1),\hat\delta_1(\tau_2),\hat\delta_2(\tau_1),\hat\delta_2(\tau_2)\}$ is
\begin{equation}
    \begin{pmatrix}\hat\bV_1&\hat\bV_2^{*}\\ \hat\bV_2^{*}&\hat\bV_2^{*}\end{pmatrix},
    \label{eq:blockV}
\end{equation}
with $\hat\bV_1$ the estimated covariance matrix over $(\tau_1,\tau_2)$. 
The projection only fixes the amount of $\alpha$ spent at the interim. 
For hypothesis $H_{0k}$, the interim boundary $u_{1k}$ could be recalculated from the chosen spending function at the projected information fraction \[ \hat f_k^*=\frac{\hat V_2^*(\tau_k)}{\hat V_1(\tau_k)}, \] or the originally planned interim boundary \[ u_{1k}^{\mathrm{plan}} =\Phi^{-1}(1-\alpha_{1k}^{\mathrm{plan}}) \] could be retained, where $\alpha_{1k}^{\mathrm{plan}}$ was determined from the planned information fraction \[ f_k^{\mathrm{plan}} =\frac{V_{2,k}^{\mathrm{plan}}}{V_{1,k}^{\mathrm{plan}}}. \]
In either case, let $\alpha_{1k}=1-\Phi(u_{1k})$ denote the actual interim type I error spent. At the final analysis $\hat V_2(\tau_k)$ is observed, and the final boundary $u_{2k}$ solves
\begin{equation}
    P(Z_1\le u_{1k},\,Z_2>u_{2k})=\alpha-\alpha_{1k},\qquad\corr(Z_1,Z_2)=\sqrt{\hat f_k},
    \label{eq:finalbound}
\end{equation}
with the observed $\hat f_k$. 
This is information-based monitoring in the sense of Lan and DeMets \cite{jennison1999group}. 
A wrong projection moves $\alpha$ between the looks but leaves the total at $\alpha$, so the design assumptions behind $\hat\bV_2^*$ affect the efficiency of the interim, but not the validity of the test.

Two small caveats apply. 
First, \eqref{eq:blockV} is a valid covariance matrix only if $\hat\bV_1-\hat\bV_2^*$ is positive semidefinite, and \eqref{eq:finalbound} needs $\hat f_k<1$. 
An interim near the end of accrual will often give $f_k$ close to $1$ and render $\hat\bV_1-\hat\bV_2$ nearly singular. In practice, this problem usually does not arise because interim analyses very close in time to the final analysis are not reasonable from clinical, operational, ethical and commercial perspectives and hence very uncommon.

Second, $\hat\bV_1$ exists only if the interim KM curves are defined on $[0,\tau_2]$. This means that at the interim, there must be a sufficient number of patients who have reached $\tau_2$.

A further practical constraint is that the interim KM curves must be defined up to $\tau_2$. This requires $T_1>\tau_2$, so that some patients can have reached $\tau_2$, but this condition alone is not sufficient: the risk set at $\tau_2$ must also be non-negligible (Section~\ref{sec:gsdssize}). If the interim KM curve of either arm ends before $\tau_2$, $H_{02}$ cannot be tested at the interim. Our implementation then sets $Z_1(\tau_2)=-\infty$ and still reserves $\alpha_{12}$ for the interim, which is conservative.

Because $\hat\bV_1$ is estimated from the observed interim risk sets, the analysis-stage construction also accommodates deviations of the realized accrual pattern from that assumed at the design stage; this is examined in Section~\ref{sec:sim} and Appendix~\ref{app:sim}.

\subsection{Sample size and interim timing}\label{sec:gsdssize}
Sections~\ref{sec:gsd1} and~\ref{sec:gsd2} give power at a given sample size. 
The same quantities give the sample size and the calendar time of the interim, but for RMST these are two separate problems.

In a conventional event-driven time-to-event design, one typically first determines the number of events required for the target power and then translates this into a sample size and trial duration under assumptions about accrual and follow-up. Here, the assumed piecewise-exponential survival distributions allow these steps to be combined. Sections~\ref{sec:gsd1} and~\ref{sec:gsd2} give the resulting power calculations for a specified sample size, accrual period, and analysis time. Conversely, these calculations can be used to determine the sample size required for a target power and to choose the calendar time of the interim analysis.

\subsubsection{Sample size} Once the joint distribution \eqref{eq:Zdist} has been specified by way of specifying all the parameters for the piecewise exponential distribution in section \ref{sec:fixed}, power under the design alternative can be calculated for any given sample size from the corresponding multivariate normal probabilities, for example using the \texttt{mvtnorm} package in R. For fixed accrual and analysis times, $\bR$ does not depend on $n$, whereas the components of $\bmu$ increase proportionally to $\sqrt{n}$. The sample size required to attain a specified power can therefore be obtained by numerical inversion of the power calculation, or by a grid search over $n$. For a resulting sample size, the assumed piecewise-exponential model and accrual pattern also give the expected number of events by each analysis time. Thus the design can be summarized both in terms of the required number of patients and the corresponding expected number of events. Since both quantities depend on the assumed survival distributions, sample size, event counts and power should be examined under plausible variations of the baseline hazards and treatment effects.

\subsubsection{Timing of the interim analysis} The timing of the interim analysis is primarily a practical design choice. For a proposed calendar time $T_1$, the information fractions $f_k$ at the different truncation times can be calculated from \eqref{eq:finfo}. Conversely, if a particular information fraction is desired for the primary truncation time $\tau_1$, the corresponding calendar time can be found numerically. The information fraction at $\tau_2$ is then determined by the same calendar time and will generally be different. An important practical consideration is that enough patients must have sufficient follow-up for the interim KM curves to be reliably estimated up to the longest truncation time $\tau_2$. Thus, an interim should not be placed too soon after patients first have the opportunity to reach $\tau_2$. The number of patients expected to remain at risk at $\tau_2$ provides a simple way of assessing this. Under uniform accrual over $(0,A)$, the expected number at risk in the control arm at calendar time $T_1$ is \[ n_c S_c(\tau_2)e^{-\eta\tau_2} \min\left\{\frac{(T_1-\tau_2)_+}{A},1\right\}. \] In practice, the proposed interim time can therefore be checked against a minimum acceptable risk set at $\tau_2$. We use 20 patients per arm as a conservative working value in the numerical examples, but this is a design choice rather than a theoretically determined threshold.

\subsubsection{Design algorithm}\label{sec:algorithm} A group sequential design for testing RMSTs at two truncation times can be obtained as follows.  Designs for testing more than two hypotheses follow the same route, hence are omitted here. \begin{enumerate}  \item Specify the PE survival distributions, accrual and dropout assumptions, truncation times $\tau_1$ and $\tau_2$, and the final analysis time $T_2$. The latter should provide adequate follow-up for both truncation times; setting $T_2\ge A+\tau_2$ ensures that all enrolled patients have had the opportunity to reach $\tau_2$. 
\item Choose a practically useful calendar time $T_1$ for the interim analysis. For each candidate $T_1$, calculate the information fractions $f_k=V_2(\tau_k)/V_1(\tau_k)$. The same $T_1$ will generally give different information fractions for $\tau_1$ and $\tau_2$. In addition, check that sufficiently many patients are expected to remain at risk at $\tau_2$ for reliable estimation of the interim KM curve. 
\item Using the joint distribution \eqref{eq:Zdist}, calculate the interim and final boundaries for the chosen error-spending and multiplicity procedure and calculate power for a given sample size. \item Determine the sample size required for the target power by numerical inversion of the power calculation. At the resulting sample size, report the expected numbers of patients and events at the interim and final analyses. 
\item Repeat the calculations under plausible variations of the assumed baseline hazards and treatment effects to assess the sensitivity of the design assumptions. \end{enumerate}

%=====================================================================
\begin{figure}[!htbp]
    \centering
    \includegraphics[width=0.95\textwidth]{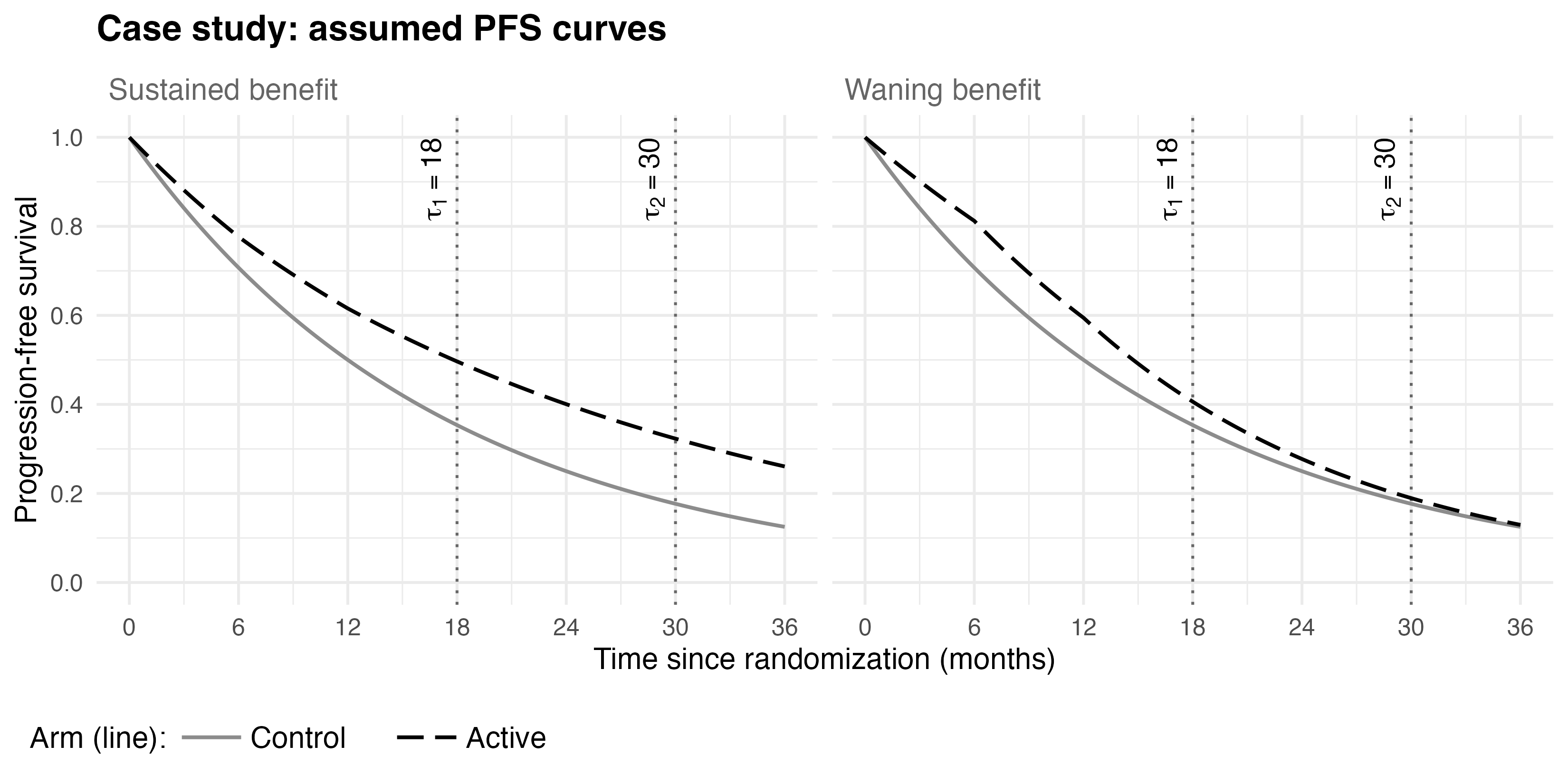}
    \caption{Case study: assumed PFS curves of the control arm (solid) and the active arm (dashed) in the sustained (left) and waning (right) scenarios. The dotted vertical lines mark the truncation times $\tau_1=18$ and $\tau_2=30$ months.}
    \label{fig:exsurv}
\end{figure}

\section{Case study}\label{sec:case}
The case study is a hypothetical trial of progression-free survival (PFS) with 1:1 randomization, motivated by real clinical trial scenarios. 
In each arm, PFS follows a three-piece exponential distribution with change points at 6 and 12 months. 
The control hazard is constant, with a median PFS of 12 months. 
Patients enroll uniformly over an $A=30$ months period and drop out independently at $10\%$ per year. 
The final analysis is at $\Tfin=48$ months, so every patient has at least 18 months of potential follow-up. 
We choose $\tau_1=18$ and $\tau_2=30$ months. 
At the final analysis, every patient can have been followed to $\tau_1$ and $60\%$ of the patients to $\tau_2$.  At $N=700$, about 29 control patients are expected to be at risk at $\tau_2$. 
Two scenarios share this structure and differ in the active-arm hazard ratios on the three pieces:
\begin{itemize}[nosep]
    \item \emph{sustained benefit}, $\mathrm{HR}=(0.73,0.67,0.62)$, with $\delta(\tau_1)=1.59$ and $\delta(\tau_2)=3.37$ months;
    \item \emph{waning benefit}, $\mathrm{HR}=(0.60,0.90,1.10)$, with $\delta(\tau_1)=1.38$ and $\delta(\tau_2)=1.73$ months.
\end{itemize}
Figure~\ref{fig:exsurv} shows the assumed PFS curves. 

All tests are one-sided at $\alpha=0.025$. 
The group sequential designs have one interim analysis at $\Tint=24$ months and use O'Brien--Fleming boundaries. 
We compare four designs:
\begin{description}[leftmargin=2.6em,labelwidth=2.2em,nosep]
    \item[D1] a fixed design that tests a single truncation time, $\tau_1$ or $\tau_2$;
    \item[D2] a fixed design that tests both with the single-step Dunnett test of Section~\ref{sec:multitau};
    \item[D3] a group sequential design that tests $\tau_1$ (Section~\ref{sec:gsd1});
    \item[D4] the group sequential Dunnett test of Section~\ref{sec:gsd2}.
\end{description}
Alongside D3 we report the hierarchical strategies A and B of Section~\ref{sec:gsd2}, which test $H_{02}$ only after $H_{01}$ has been rejected. 
At the interim no patient has yet been followed for 30 months, so $\tau_2$ is tested only at the final analysis, and no $\alpha$ is spent on it at the interim. 
Boundaries are calculated under $H_0$, with the control distribution in both arms, and power under each scenario. 
For D2 and D4, power is the probability of rejecting at least one of $H_{01}$ and $H_{02}$. 
All numbers in this section are computed from the formulae of Sections~\ref{sec:fixed} and~\ref{sec:gsd}, without simulation; Appendix~\ref{app:case} checks them by simulation.

\paragraph{Interim analysis.}
At 24 months, $80\%$ of the patients have enrolled, and at $N=700$ about 21 control patients are expected to be at risk at $\tau_1$. 
Under $H_0$ the information fraction at $\tau_1$ is $0.62$, so the interim and final statistics at $\tau_1$ have correlation $0.79$; the final statistics at $\tau_1$ and $\tau_2$ have correlation $0.93$. 
The boundaries are $2.089$ for both truncation times in D2; $2.53$ at the interim and $2.00$ at the final in D3, which spends $0.0057$ at the interim; and, in D4, the same interim boundary for $\tau_1$ and $2.13$ at the final for both truncation times. 
Because $\tau_1$ equals the minimum follow-up, the information at $\tau_1$ is complete at the final analysis. 

\begin{table}[!htbp]
\centering
\caption{Case study: power at $N=700$ and total sample size for $80\%$ and $90\%$ power ($N_{80}$, $N_{90}$). The interim of D3 and D4 is at 24 months and tests $\tau_1$ only. $\RPA$ and $\RPB$ are the probabilities of rejecting $H_{02}$ under strategies A and B.}
\label{tab:case}
\vspace{6pt}
\small
\begin{tabular}{lcccccc}
\toprule
 & \multicolumn{3}{c}{Sustained benefit} & \multicolumn{3}{c}{Waning benefit} \\
\cmidrule(lr){2-4}\cmidrule(lr){5-7}
Design & Power & $N_{80}$ & $N_{90}$ & Power & $N_{80}$ & $N_{90}$ \\
\midrule
D1, $\tau=18$ & 0.897 & 528 & 708 & 0.820 & 666 & 890 \\
D1, $\tau=30$ & 0.981 & 338 & 452 & 0.588 & 1154 & 1546 \\
D2, Dunnett & 0.975 & 366 & 486 & 0.787 & 724 & 960 \\
D3, GSD $\tau=18$ & 0.893 & 536 & 718 & 0.815 & 674 & 902 \\
D4, GSD Dunnett & 0.972 & 374 & 496 & 0.782 & 732 & 970 \\
Strategy A, $\RPA(H_{02})$ & 0.386 & & & 0.242 & & \\
Strategy B, $\RPB(H_{02})$ & 0.893 & & & 0.585 & & \\
\bottomrule
\end{tabular}
\end{table}

\begin{figure}[!htbp]
    \centering
    \includegraphics[width=0.95\textwidth]{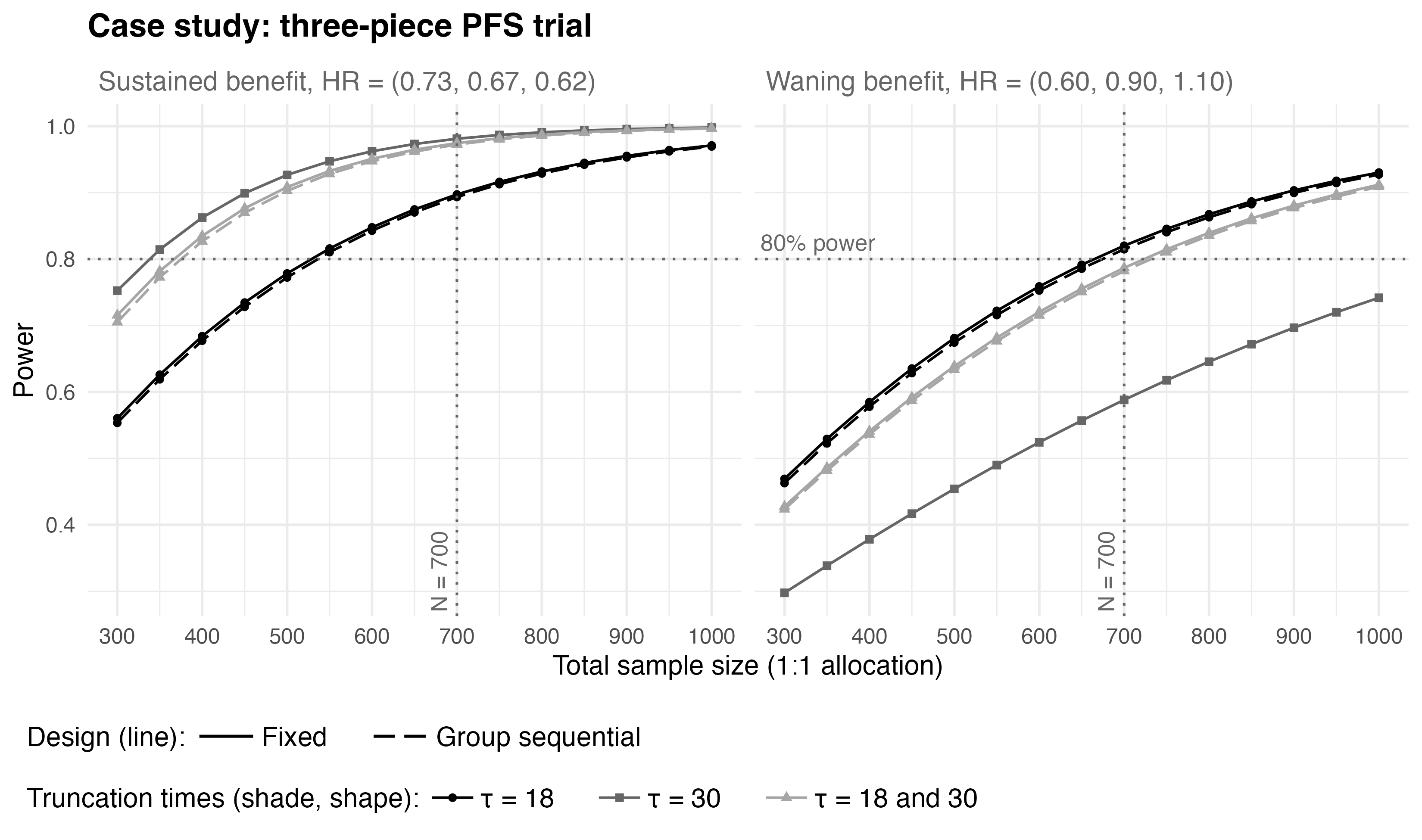}
    \caption{Case study: power against the total sample size $N$ in the sustained (left) and waning (right) scenarios. Shade and plotting symbol give the truncation times tested ($\tau_1=18$, $\tau_2=30$, or both), and line type separates fixed (solid) from group sequential (dashed) designs. The vertical dotted line marks $N=700$ and the horizontal dotted line $80\%$ power.}
    \label{fig:exN}
\end{figure}

\paragraph{Power at $N=700$.}
Power depends on the truncation time, in opposite directions in the two scenarios: under a sustained benefit it is $0.897$ at $\tau_1$ and $0.981$ at $\tau_2$, and under a waning benefit $0.820$ at $\tau_1$ and $0.588$ at $\tau_2$.
The Dunnett test D2 has power $0.975$ (sustained) and $0.787$ (waning), within $0.006$ and $0.033$ of the single choice with higher power and well above the one with lower power. 
Testing both truncation times therefore costs little power, whereas choosing the "wrong" one can cost much. Figure~\ref{fig:exN} shows that this holds at every sample size. 
The interim also costs little: the power of D3 and D4 is less than $0.01$ below that of D1 at $\tau_1$ and of D2, and they stop at the interim with probability $0.51$ (sustained) and $0.39$ (waning).

\paragraph{Hierarchical strategies.}
Since $H_{02}$ cannot be tested at the interim, the two strategies differ sharply. 
Strategy A stops the trial when $H_{01}$ is rejected at the interim, so if that happens $H_{02}$ is never tested. Rejection probabilities for $H_{02}$ are thus low: $0.386$ and $0.242$. 
Strategy B continues to the final analysis and rejects $H_{02}$ with probability $0.893$ and $0.585$, close to its upper bound, the smaller of the power of D3 and of D1 at $\tau_2$. 
Its price is that the trial always runs to 48 months: an early rejection of $H_{01}$ no longer shortens the trial.

\paragraph{Sample size.}
D1 uses the closed form \eqref{eq:ssize}, and D2--D4 use root-finding; because the interim is at a fixed calendar time, the correlation matrix does not depend on $N$ (Section~\ref{sec:gsdssize}). 
For $80\%$ power, D2 needs $366$ and $724$ patients, slightly more than the better single truncation time ($338$ and $666$) and far fewer than the worse one ($528$ and $1154$). 
The interim adds 8 patients for $80\%$ power and 10 to 12 for $90\%$ power, an inflation factor of $1.01$--$1.02$.

\paragraph{Choice of the interim time.}
At $N=700$, the interim at 24 months costs about $0.005$ power (Table~\ref{tab:case}). 
In return, under a sustained benefit, it stops the trial with probability $0.51$, which saves on average $10\%$ of the patients (those not yet enrolled) and $25\%$ of the trial duration. 
For any interim between 20 and 34 months, the power cost stays below $0.01$; the expected patient saving is largest between 22 and 24 months, and the expected time saving near the end of accrual, between 28 and 29 months.

%=====================================================================

\section{Simulation studies}\label{sec:sim}
We ran five simulation studies to compare the proposed power calculations with the empirical power. 
Data were generated from the PE model and analyzed with KM-based estimates, so the design uses the PE model and the analysis does not. 
Studies 1 and 2 use a fixed sample and validate the single-$\tau$ power formulae and the Dunnett calculation. 
Studies 3--5 simulate a group sequential trial with staggered accrual, analyses at fixed calendar times and Greenwood-type variances. 
They examine whether the design-stage calculations reproduce the operating characteristics of the nonparametric analysis (Study 3), whether a trial analyzed entirely with the estimates of Section~\ref{sec:gsdest} achieves the same agreement (Study 4), and how both analyses behave when accrual departs from the design (Study 5). 
In all studies patients drop out at $10\%$ per year and tests are one-sided at $\alpha=0.025$; Study 1 also reports the two-sided test at $\alpha=0.05$. 

\begin{figure}[!htbp]
    \centering
    \includegraphics[width=\textwidth]{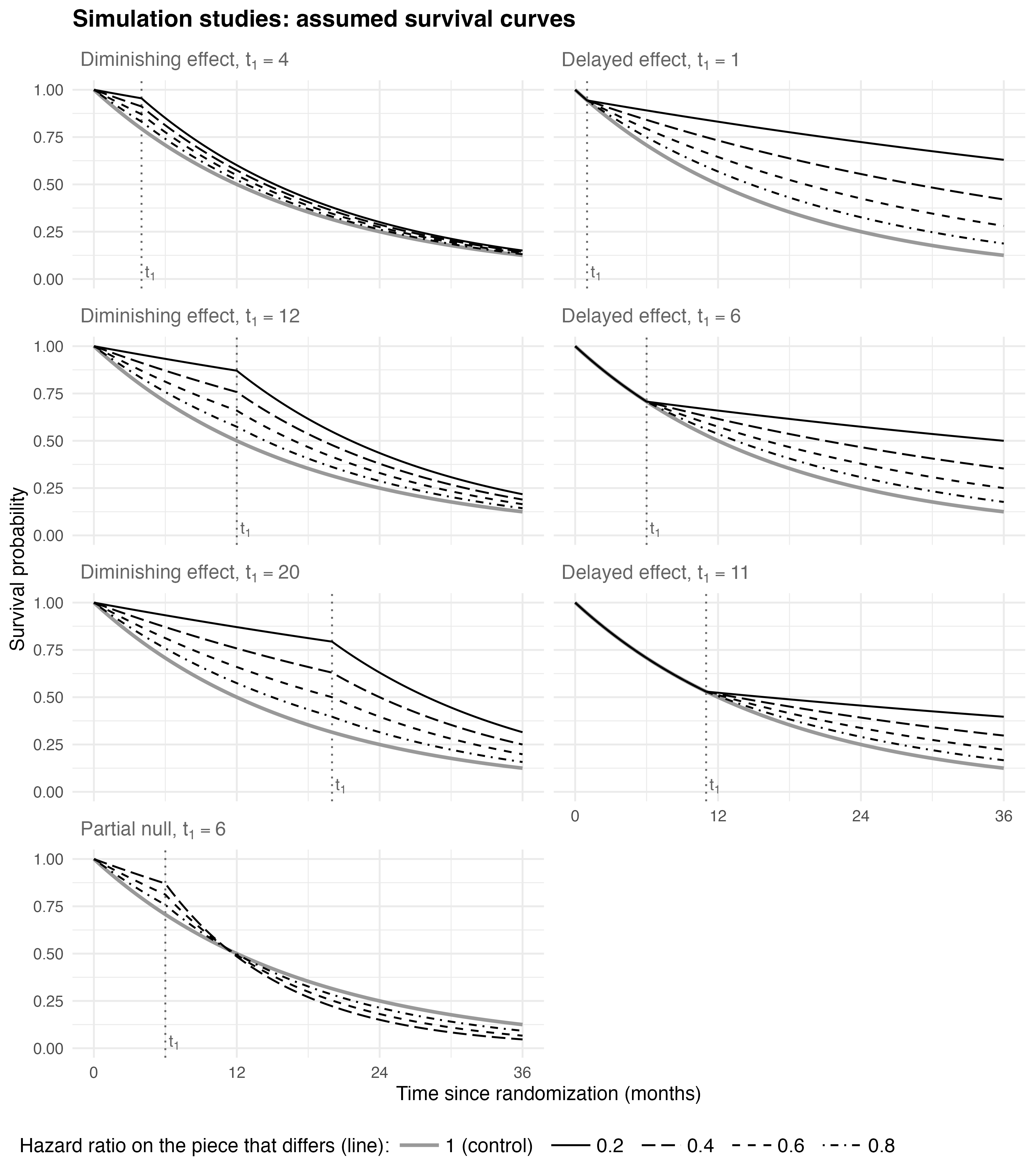}
    \caption{Simulation studies: assumed survival curves. The control arm (thick grey) is exponential with median $12$ months; the active arm (black) is two-piece exponential with change point $t_1$ (dotted vertical line). Left column, first three rows: diminishing-effect family ($\mathrm{HR}_2=1$), with line type giving $\mathrm{HR}_1$. Right column: delayed-effect family ($\mathrm{HR}_1=1$), with line type giving $\mathrm{HR}_2$. Bottom left: three of the five additional scenarios of Study 3 ($\mathrm{HR}_1=0.4$, $0.6$ and $0.8$), in which the curves cross and $H_{01}$ is false while $H_{02}$ is true; line type gives $\mathrm{HR}_1$, and the later hazard ratio is chosen so that $\delta(24)=0$. The other panels show four values of the hazard-ratio grid.}
    \label{fig:simsurv}
\end{figure}

The simulations do not reuse the two scenarios of the case study (Section~\ref{sec:case}); they use a simpler survival model. 
The control arm is exponential with a median of $12$ months. 
The active arm is two-piece exponential with one change point $t_1$, and the effect lies either before or after it: 
\begin{itemize}[nosep]
    \item \emph{diminishing-effect family}: hazard ratio $\mathrm{HR}_1<1$ up to $t_1$ and $1$ afterwards, with $t_1\in\{4,12,20\}$;
    \item \emph{delayed-effect family}: hazard ratio $1$ up to $t_1$ and $\mathrm{HR}_2<1$ afterwards, with $t_1\in\{1,6,11\}$.
\end{itemize}
The hazard ratio runs over $0.1,0.2,\dots,1$. 
Throughout this section and Appendix~\ref{app:sim}, a \emph{scenario} is one combination of family, change point, hazard ratio and truncation time(s). 
Figure~\ref{fig:simsurv} shows the survival curves of both families, together with the five crossing-curve scenarios added in Study 3. 
Table~\ref{tab:sim} summarizes the results, and Appendix~\ref{app:sim} gives the details of each study. 

\begin{table}[!htbp]
\centering
\caption{Summary of the simulation studies. ``Calculated vs simulated'' compares the rejection probability from our formulae with the simulated one; ``difference'' is the absolute value of the gap. ``Type I error'' is the simulated rejection probability when the tested hypothesis is true. All type I errors are to be read against $\alpha=0.025$. They are reported for Studies 2, 3 and 5, in which the rejection boundaries depend on the correlation or the information fractions from our calculation, or on their estimates, so that the type I error checks this calculation.}
\label{tab:sim}
\vspace{1pt}
\small
\begin{tabular}{@{}lp{0.20\textwidth}p{0.27\textwidth}p{0.43\textwidth}@{}}
\toprule
 & Question & Scenarios & Main results \\
\midrule
1 & \raggedright Does the power formula for one $\tau$ match the KM-based test of \texttt{survRM2}? & \raggedright Both families, $\tau\in\{6,16,26,36\}$ (diminishing) or $\{2,9,16,23\}$ (delayed): 240 scenarios. Fixed sample, 350 patients per arm, 5{,}000 replicates. & \raggedright \emph{Calculated vs simulated:} mean difference $0.003$, largest $0.021$ (Monte Carlo SE at most $0.007$). \tabularnewline \addlinespace
2 & \raggedright Does the Dunnett calculation match, and how much power does testing two $\tau$ cost? & \raggedright Both families, $(\tau_1,\tau_2)=(12,24)$ (diminishing) or $(24,36)$ (delayed): 60 scenarios. Fixed sample, 350 patients per arm, 20{,}000 replicates. & \raggedright \emph{Calculated vs simulated:} largest difference $0.009$ (Dunnett) and $0.008$ (single $\tau$).\newline \emph{Type I error} of the Dunnett test: $0.0246$--$0.0275$.\newline \emph{Power}: Dunnett is close to the better single-$\tau$ test; e.g.\ at $t_1=11$, $\mathrm{HR}_2=0.4$: $0.852$ ($\tau=36$ alone), $0.827$ (Dunnett), $0.359$ ($\tau=24$ alone). \tabularnewline \addlinespace
3 & \raggedright Do the group sequential calculations match under staggered accrual? & \raggedright The 60 scenarios of Study 2, plus 5 scenarios with $H_{01}$ false and $H_{02}$ true. Uniform accrual over $A=72$ months, interim at month $54$, final at $A+\tau_2$. $10{,}000$ replicates ($40{,}000$ for the 5 extra scenarios). & \raggedright \emph{Calculated vs simulated:} mean difference $0.002$, largest $0.010$.\newline \emph{Type I error} of $H_{01}$: $0.024$--$0.025$.\newline \emph{Type I error of $H_{02}$ when $H_{01}$ is false:} $0.007$--$0.015$ (strategy A), $0.024$--$0.026$ (strategy B). \tabularnewline \addlinespace
4 & \raggedright Does the agreement hold when everything is estimated from the trial data (Section~\ref{sec:gsdest})? & \raggedright Same scenarios and replicates as Study 3. The final variance is projected from one fixed design alternative per family. & \raggedright \emph{Calculated vs simulated:} largest difference $0.009$ ($H_{01}$), $0.011$ (strategy A), $0.008$ (strategy B). The mean estimates of $f_k$ and $\rho_1$ are close to the true values. \tabularnewline \addlinespace
5 & \raggedright What happens if accrual is not uniform, as the design assumed? & \raggedright One change point per family ($t_1=12$ diminishing, $t_1=6$ delayed), $\mathrm{HR}\in\{0.4,0.6,0.8,1\}$: 8 scenarios, each under uniform, ramp-up and front-loaded accrual. $100{,}000$ replicates. & \raggedright \emph{Type I error} of $H_{01}$ with boundaries fixed at the design stage: $0.0258$--$0.0263$ (uniform), $0.0271$--$0.0277$ (ramp-up), $0.0231$--$0.0233$ (front-loaded). With boundaries from the estimated $\hat f_k$: $0.025$--$0.026$ under all three. \tabularnewline
\bottomrule
\end{tabular}
\end{table}

The calculated and simulated rejection probabilities agree closely in all studies. 
The Wald-type test with Greenwood variance is slightly liberal at $350$ patients per arm, for fixed and group sequential designs alike: its type I error is $0.026$ on average in Study 1 (Appendix~\ref{app:sim}), and $0.027$ in the simulation check of the case study (Appendix~\ref{app:case}). 
Replacing the design-stage quantities by their estimates has no detectable effect (Study 4). 
Using the final correlation $\rho_2$ at both looks (Section~\ref{sec:gsd2}) also changes power very little. 
The boundaries of strategies A and B do not use $\rho$, so these tests remain the same and only their calculated power changes, by about $0.01$ at most. The power of the group sequential Dunnett test is unchanged to three decimals (Appendix~\ref{app:onerho}). 
Boundaries fixed from the planned information fractions are sensitive to the accrual pattern (type I error $0.027$--$0.028$ under ramp-up and $0.023$ under front-loaded accrual), whereas boundaries from the estimated $\hat f_k$ keep it at $0.025$--$0.026$ (Study 5). 
Re-estimating $f_k$ does not remove one problem. 
In the delayed-effect family under ramp-up accrual only $6\%$ of the cohort enrolls in the first $18$ months, and the interim KM curves fail to reach $\tau_2=36$ in $14$--$26\%$ of trials. 
Strategy A then rejects $H_{02}$ less often than calculated: at $\mathrm{HR}_2=0.4$ its simulated power is $0.881$ in the analysis-stage procedure and $0.864$ in the design-based analysis, against a calculated value of about $0.94$. Strategy B is almost unaffected. 
The condition $\tau_2<T_1<A+\tau_1$ concerns calendar time only, so it does not guarantee that enough patients are at risk at $\tau_2$. 
A design that must be robust to slow accrual should check the expected number of patients at risk at $\tau_2$ (Section~\ref{sec:gsdssize}) under a pessimistic accrual assumption, or prefer strategy B.

%=====================================================================
\section{Conclusion}\label{sec:concl}
We derived closed-form design calculations for RMST-based tests under piecewise exponential event times, covering fixed designs, tests at several truncation times, and group sequential designs with staggered accrual. 
For RMST at one truncation time, power and sample size depend only on $\delta(\tau)$ and $\sigma^2(\tau)$, not on an event count. 
The test statistics of RMSTs at different truncation times are strongly and positively correlated (null correlations of $0.89$ to $0.96$ in our examples). The Dunnett-type test that uses this correlation has power close to that of the better single truncation time and well above that of the worse one.

For group sequential designs, three results matter in practice. 
First, at a fixed truncation time, the interim and final RMST statistics have independent increments even when the interim uses all accrued data, but the information fraction is a ratio of variances that depends on accrual and on $\tau$. 
It is bounded by the enrolled fraction and the share of patients with complete follow-up, and differs between the truncation times, with the longer one having the smaller fraction. 
Second, the interim has to be specified in calendar time. 
A count of patients or events does not determine the information, and the interim must fall in a window defined by the truncation times and the accrual period, with enough patients at risk at the longest truncation time. 

Third, an analysis that estimates the joint distribution from the realized risk sets keeps the type I error close to nominal when accrual differs from the design, whereas monitoring on planned information inflates it slightly under ramp-up accrual. 
The interim and final analyses have different cross-$\tau$ correlations. 
For an interim look during accrual, however, the final correlation can be used at both looks with a negligible effect on power, which avoids computing the interim correlation and its exponential integrals. 
A fixed testing order costs power.  Hierarchical strategies reject the secondary hypothesis less often than a single test at that truncation time, and strategy A, which stops at an interim rejection of the primary hypothesis, loses more than strategy B.

The use of common analysis times for all truncation times is not the only possible choice. If $\tau_1$ represents an earlier clinically relevant horizon and $\tau_2$ a later one, $H_{01}$ may be tested once at an earlier analysis, when follow-up to $\tau_1$ is sufficiently mature, and $H_{02}$ once at a later analysis, when follow-up to $\tau_2$ is sufficiently mature. This avoids repeated testing of either hypothesis and the need to choose an interim time that is simultaneously suitable for both truncation times. Multiplicity across the two hypotheses must nevertheless be controlled, for example, by a hierarchical procedure that tests each hypothesis at the full level $\alpha$ in a prespecified order. Such a design may be attractive when the two truncation times represent distinct clinical objectives associated with different stages of trial follow-up.

The study has  the following limitations. 
The design calculations assume PE event times and, for the closed-form censoring distribution, uniform accrual; other accrual patterns require a numerical censoring distribution or the realized risk sets. The independent-increments result also assumes that the event-time distribution does not depend on the calendar time of entry, that is, no drift in the patient population during accrual. 
Our simulations generate data from the PE family, so they do not assess how well a PE approximation captures the true hazard shape at the design stage; the analysis is nonparametric, but the design inputs are not. 
We treat two truncation times, two looks and efficacy boundaries with O'Brien--Fleming spending, and do not consider futility stopping. 
The Wald-type test is slightly liberal at moderate sample sizes, and the threshold of 20 patients for the risk set is a convention and not a derived constant. 

Extensions include more looks and truncation times, other accrual patterns, futility boundaries, and confidence intervals after sequential testing. 
The calculations take seconds; the R code is available at \coderepo\ (Appendix~\ref{app:code}).

%=====================================================================
\clearpage
\appendix
\counterwithin{figure}{section}

\section{Two-piece exponential distribution}\label{app:two}
Here we present simple expressions for $K=2$ of the general formulae \eqref{eq:thetaK}--\eqref{eq:sigmaK}. 
Let the hazard be $\lambda_1$ on $(0,t_1]$ and $\lambda_2$ afterwards, with $\tau>t_1$. 
Then
\begin{equation*}
    \theta(\tau)=\frac{1-e^{-\lambda_1t_1}}{\lambda_1}+e^{-\lambda_1t_1}\,\frac{1-e^{-\lambda_2(\tau-t_1)}}{\lambda_2}.
\end{equation*}
The function $q(t,\tau)=\int_t^\tau S(u)\,\dd u$ is
\begin{equation*}
    q(t,\tau)=\begin{cases}
    \dfrac{e^{-\lambda_1t}-e^{-\lambda_1t_1}}{\lambda_1}+e^{-\lambda_1t_1}\dfrac{1-e^{-\lambda_2(\tau-t_1)}}{\lambda_2}, & t<t_1,\\[3mm]
    e^{-\lambda_1t_1-\lambda_2(t-t_1)}\dfrac{1-e^{-\lambda_2(\tau-t)}}{\lambda_2}, & t\ge t_1,
    \end{cases}
\end{equation*}
and, with exponential dropout at rate $\eta$,
\begin{equation*}
    \sigma^2(\tau)=\lambda_1\int_0^{t_1}\frac{q(u,\tau)^2}{e^{-\lambda_1u}e^{-\eta u}}\,\dd u+\lambda_2\int_{t_1}^{\tau}\frac{q(u,\tau)^2}{e^{-\lambda_1t_1}e^{-\lambda_2(u-t_1)}e^{-\eta u}}\,\dd u .
\end{equation*}

For a general censoring survival function $G$, we can replace $e^{-\eta u}$ by $G(u)$, although it may not lead to analytical formulae as above.

%---------------------------------------------------------------------
\section{Proofs}\label{app:proofs}
\paragraph{Proof of Proposition~\ref{prop:f}.}
At $T_2\ge A+\tau$ we have $\omega_{T_2}\equiv1$ on $[0,\tau]$. 
By \eqref{eq:Gaccrual}, for each arm $r$ the integrands of $\sigma_r^2(\tau;T_1)$ and $\sigma_r^2(\tau;T_2)$ differ only by the factor $1/\omega_{T_1}(t)$: if $g_r\ge0$ denotes the integrand of $\sigma_r^2(\tau;T_2)$, then $\sigma_r^2(\tau;T_1)=\int_0^\tau g_r(t)/\omega_{T_1}(t)\,\dd t$. 
The function $\omega_{T_1}(t)=\min\{\max((T_1-t)/A,0),1\}$ is non-increasing in $t$. 
With $T_1>\tau$, for every $t\in[0,\tau]$
\begin{equation*}
    L\equiv\min\Bigl\{\frac{T_1-\tau}{A},1\Bigr\}\le\omega_{T_1}(t)\le\min\Bigl\{\frac{T_1}{A},1\Bigr\}\equiv U .
\end{equation*}
Hence $\sigma_r^2(\tau;T_1)$ lies between $\sigma_r^2(\tau;T_2)/U$ and $\sigma_r^2(\tau;T_2)/L$, so $L\le\sigma_r^2(\tau;T_2)/\sigma_r^2(\tau;T_1)\le U$ for each arm. 
By \eqref{eq:finfo}, $f(\tau)=\sum_r\sigma_r^2(\tau;T_2)/\sum_r\sigma_r^2(\tau;T_1)$ is a ratio of sums, which lies between the smallest and the largest of the two arm-wise ratios, and therefore in $[L,U]$. \hfill$\square$

\paragraph{Proof of Lemma~\ref{lem:cross} (sketch).}
We use the argument of Scharfstein et al.\ \cite{scharfstein1997semiparametric}.  An easy way to link the KM-based RMST to their general semi-parametric models is to consider the KM estimate as a weighted sum of event indicators \cite{SattenDatta2001}.  
Consider the model in which the survival distribution of each arm is unrestricted, the event time does not depend on the calendar time of entry, and censoring is independent. 
Let $O$ be the data available at $T_m$.  
For $l\le m$, the KM-based estimator $\hat\theta_{r,l}(\tau_j)$ is a regular, asymptotically linear estimator of $\theta_r(\tau_j)$ based on $O$, with influence function $\varphi_{l,j}$. 
The estimator $\hat\theta_{r,m}(\tau_k)$ is efficient, so its influence function $\varphi_{m,k}$ is the efficient influence function and lies in the tangent space. 
The difference between the influence functions of two regular estimators of the same parameter is orthogonal to the tangent space, so $E\{(\varphi_{l,j}-\varphi_{m,j})\varphi_{m,k}\}=0$. 
Therefore $n\cov\{\hat\theta_{r,l}(\tau_j),\hat\theta_{r,m}(\tau_k)\}\to E(\varphi_{l,j}\varphi_{m,k})=E(\varphi_{m,j}\varphi_{m,k})=\gamma_r(\tau_j,\tau_k;T_m)$. 
Summing over the two independent arms gives the lemma. 
The orthogonality is informative because the assumption that the event time is independent of the entry time restricts the model, so that the interim estimator, which uses less of the data, has a different influence function from the final one. \hfill$\square$

\paragraph{Ordering of the information fractions.}
\begin{lemma}\label{lem:f2f1}
Let $T_1>\tau_2$ and $T_2\ge A+\tau_2$. For each arm, $f_r(\tau_2)\le f_r(\tau_1)$, where $f_r(\tau)=\sigma_r^2(\tau;T_2)/\sigma_r^2(\tau;T_1)$.
\end{lemma}
\begin{proof}
Drop the arm index and let $w_\tau(t)=q(t,\tau)^2\lambda(t)/\{S(t)e^{-\eta t}\}$ on $[0,\tau]$ and $p_\tau=w_\tau/\!\int w_\tau$. 
Then $1/f(\tau)=E_{p_\tau}\{1/\omega_{T_1}(t)\}$. 
For $t<\tau_1$, $p_{\tau_2}(t)/p_{\tau_1}(t)\propto\{1+c/q(t,\tau_1)\}^2$ with $c=\int_{\tau_1}^{\tau_2}S(u)\,\dd u>0$, which is non-decreasing in $t$ because $q(t,\tau_1)$ decreases in $t$. 
On $(\tau_1,\tau_2]$, $p_{\tau_1}=0$ and $p_{\tau_2}>0$. 
Hence $p_{\tau_2}$ dominates $p_{\tau_1}$ in the likelihood ratio order and so stochastically. 
Since $1/\omega_{T_1}(t)$ is non-decreasing in $t$, $E_{p_{\tau_2}}\{1/\omega_{T_1}\}\ge E_{p_{\tau_1}}\{1/\omega_{T_1}\}$, that is $f(\tau_2)\le f(\tau_1)$.
\end{proof}
\noindent The combined $f$ is a weighted harmonic mean of the two arm-wise fractions, with weights $\sigma_r^2(\tau;T_2)$ that also depend on $\tau$, so the arm-wise result does not by itself give $f_2\le f_1$ for the combined statistic. 
The inequality held in all scenarios we computed, including the $60$ scenarios of Section~\ref{sec:sim}.

%---------------------------------------------------------------------
\section{Further remarks on the group sequential construction}\label{app:remarks}
\paragraph{Arm-specific versus pooled variance.}
The statistic $Z_l(\tau)$ standardizes by the sum of the arm-specific variances. 
Li et al.\ \cite{li2025group} use a pooled variance structure. 
In the present construction the arm-specific form preserves the canonical structure: the arms are independent, so \eqref{eq:indinc} holds within each arm and the results add,
\begin{equation*}
    \cov(\hat\delta_1,\hat\delta_2)=\cov(\hat\theta_{a,1},\hat\theta_{a,2})+\cov(\hat\theta_{c,1},\hat\theta_{c,2})=\var(\hat\theta_{a,2})+\var(\hat\theta_{c,2})=\var(\hat\delta_2),
\end{equation*}
so that $f$ in \eqref{eq:finfo} is an information fraction in the usual sense. 
A pooled variance is the variance of $\hat\delta$ only if the two arms have the same survival distribution. 
Under the strong null $S_a=S_c$ the two standardizations agree asymptotically, and under contiguous alternatives they are asymptotically equivalent. 
Under the weaker null $\delta(\tau)=0$ with different survival curves, only the arm-specific form is valid. 
The choice affects finite-sample behaviour otherwise.

\paragraph{Design model versus analysis estimator.}
All design quantities come from the PE model, and the analysis uses the KM-based estimator. 
The PE model could also supply the estimator. 
The piece-specific maximum likelihood estimates $\hat\lambda_j=D_j/E_j$, with $D_j$ the number of events and $E_j$ the exposure in piece $j$, are asymptotically independent with $\var(\hat\lambda_j)\approx\lambda_j^2/D_j$. 
The delta method gives $\var\{\hat\theta_{\mathrm{PE}}(\tau)\}=\sum_jg_j(\tau)^2\lambda_j^2/D_j$ with $g_j(\tau)=\int_0^\tau\{\min(u,t_j)-t_{j-1}\}_+S(u)\,\dd u$. 
This gives an event-count interpretation of the information in terms of the piece-specific counts, and it removes the estimability constraint $T_1>\tau$ and the saturation at $A+\tau$ of Remark~\ref{rem:followup}, because exposure beyond $\tau$ still informs $\hat\lambda_j$. 
If the model is correct, $\hat\theta_{\mathrm{PE}}$ is more efficient than the KM-based estimator. We are not investigating the magnitude of the gain in this paper.

If the hazard is not piecewise constant at the pre-specified change points, $\hat\theta_{\mathrm{PE}}$ is biased, the bias does not vanish as $n$ grows, and no choice of boundary protects the type I error. 
We therefore use the PE model for design and the KM estimator for analysis, and would treat the parametric version as a sensitivity analysis.

%---------------------------------------------------------------------
\section{Simulation studies: designs and further results}\label{app:sim}
This section gives detailed design and results presented in Section \ref{sec:sim}.  All studies generate data from the PE model, drop out patients independently at $10\%$ per year ($\eta=-\log(0.9)/12$ per month), and use one-sided tests at $\alpha=0.025$ (Study 1 also reports the two-sided test at $\alpha=0.05$). 
Group sequential studies use O'Brien--Fleming boundaries. 
Each scenario has its own fixed random-number seed. 

\subsection{Study 1: fixed-sample power at one truncation time}
\begin{figure}[!tp]
    \centering
    \includegraphics[width=\textwidth]{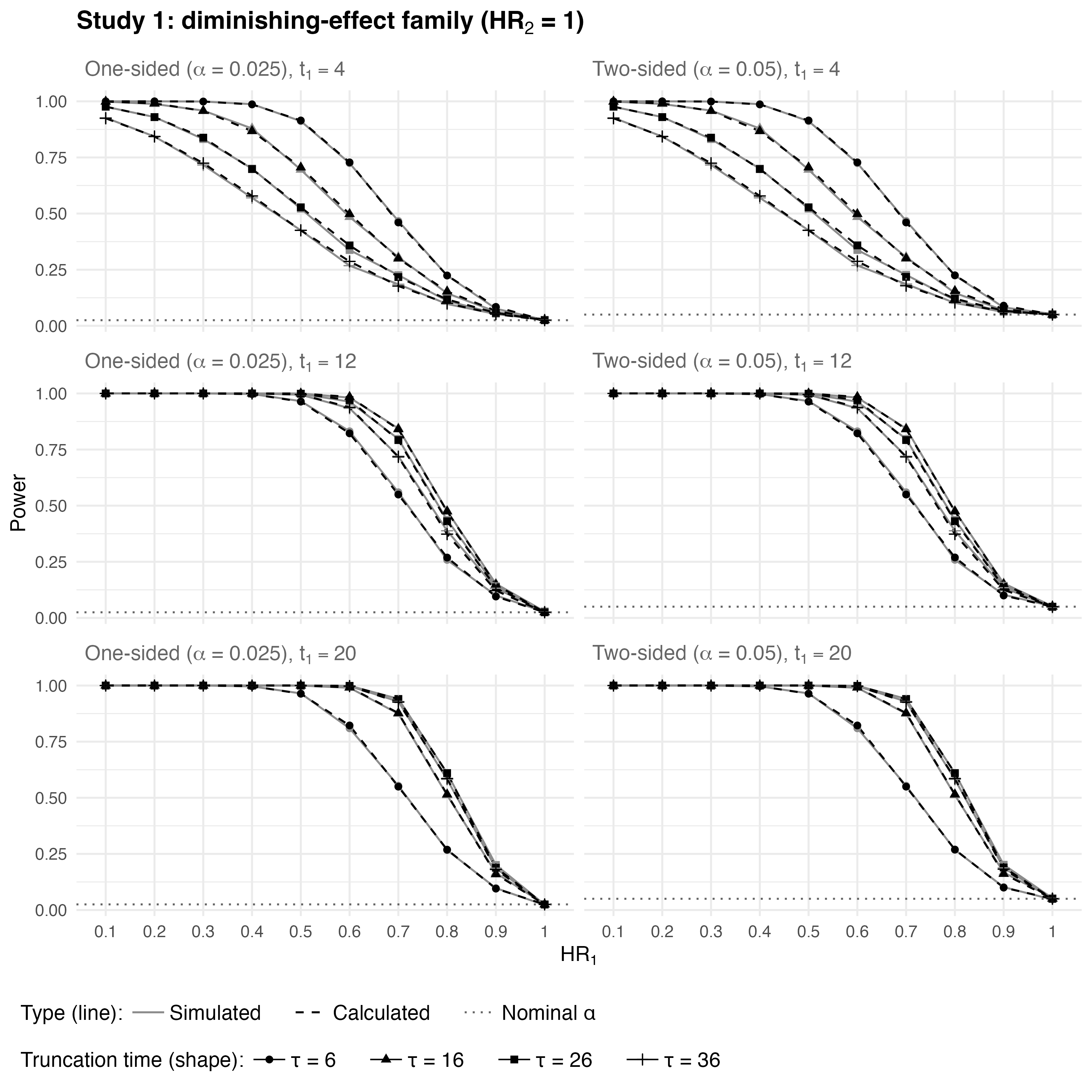}
    \caption{Study 1, diminishing-effect family ($\mathrm{HR}_2=1$). Simulated power from \texttt{survRM2} (grey solid) and calculated power (black dashed) against $\mathrm{HR}_1$, by change point $t_1$ (rows) and truncation time $\tau$ (plotting symbols). The left column shows one-sided tests at $\alpha=0.025$ and the right column two-sided tests at $\alpha=0.05$; the dotted horizontal lines mark these levels.}
    \label{fig:simple1}
\end{figure}

\begin{figure}[!tp]
    \centering
    \includegraphics[width=\textwidth]{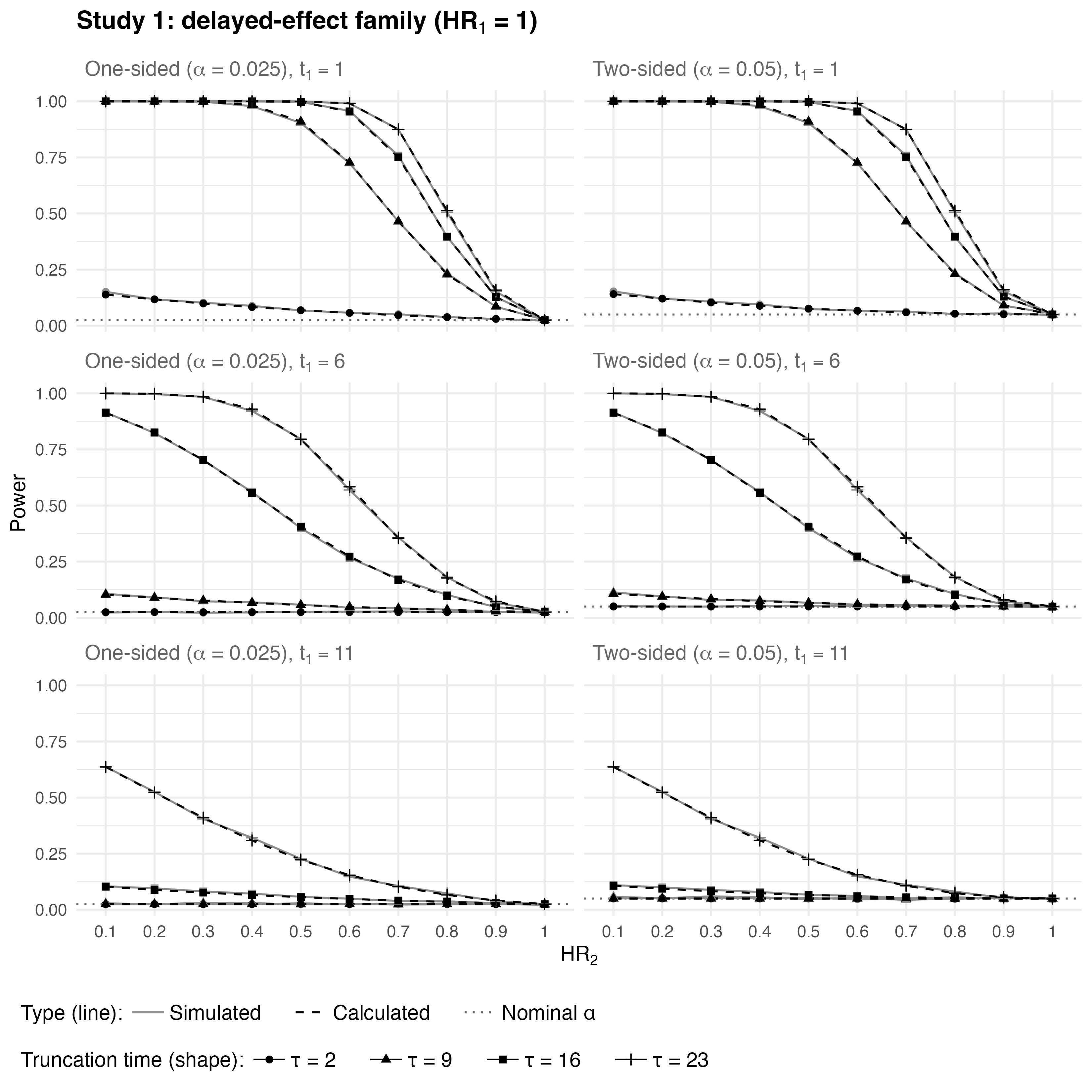}
    \caption{Study 1, delayed-effect family ($\mathrm{HR}_1=1$), with $\mathrm{HR}_2$ on the horizontal axis. Layout as in Figure~\ref{fig:simple1}.}
    \label{fig:simple2}
\end{figure}

We compare the power formulae of Section~\ref{sec:fixed} with the KM-based test of the R package \texttt{survRM2} \cite{uno2022survrm2}, with $5{,}000$ replicates per scenario and $350$ patients per arm. 
Data follow the two families of Section~\ref{sec:sim}: the control hazard is $\lambda_0$ (median $12$ months), and the active hazard is $\mathrm{HR}_1\lambda_0$ on $(0,t_1]$ and $\mathrm{HR}_2\lambda_0$ afterwards. 
The truncation times are $\tau\in\{6,16,26,36\}$ in the diminishing-effect family and $\tau\in\{2,9,16,23\}$ in the delayed-effect family. 
Figures~\ref{fig:simple1} and~\ref{fig:simple2} show that the calculated power follows the simulated power at every combination of $t_1$, $\tau$ and hazard ratio, for the two-sided test reported by \texttt{survRM2} and for its one-sided counterpart (reject if the estimated difference is positive and the two-sided $p$-value is below $0.05$). 
For each of the two tests, the mean absolute difference between simulated and calculated power over the $240$ scenarios is $0.003$ (Monte Carlo standard error at most $0.007$), with no systematic sign. 
The largest difference, $0.021$ ($t_1=4$, $\mathrm{HR}_1=0.6$, $\tau=26$), equals three standard errors, which is not unusual for the largest of $240$ comparisons. 
In the $51$ scenarios with no RMST difference ($\delta(\tau)=0$), the type I error of the one-sided test is $0.022$--$0.031$, with a mean of $0.026$. 
The Wald-type test with Greenwood variance is therefore slightly liberal at this sample size. 
The two-piece and $K$-piece implementations agree to machine precision.


\subsection{Study 2: Dunnett test at two truncation times}
\begin{figure}[!tp]
    \centering
    \includegraphics[width=\textwidth]{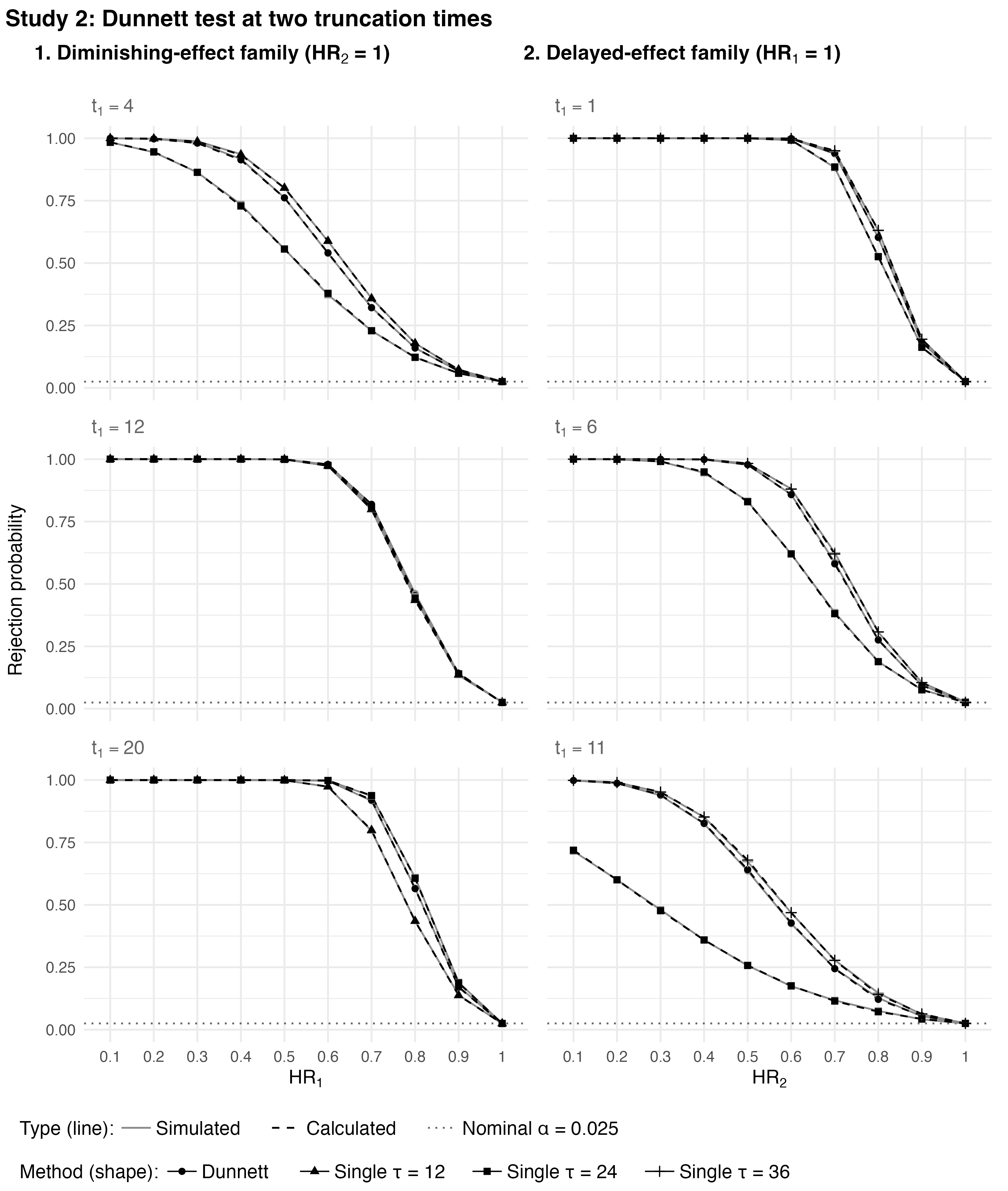}
    \caption{Study 2. Simulated (grey solid) and calculated (black dashed) rejection probabilities of the single-step Dunnett test and the two unadjusted single-$\tau$ tests (plotting symbols) for the diminishing-effect family (left column, $\tau=(12,24)$, $\mathrm{HR}_1$ on the horizontal axis) and the delayed-effect family (right column, $\tau=(24,36)$, $\mathrm{HR}_2$ on the horizontal axis). Rows correspond to the change points $t_1$. The dotted horizontal line marks $\alpha=0.025$.}
    \label{fig:dunnettsim}
\end{figure}

This study keeps the generating model, sample size, change points and hazard-ratio grid of Study 1, with $20{,}000$ replicates per scenario. 
Each scenario tests the RMST difference at two truncation times with the single-step Dunnett test and, for reference, with an unadjusted single-$\tau$ test at each time. 
For the diminishing family we use $(\tau_1,\tau_2)=(12,24)$, so that the change points $t_1=4$, $12$ and $20$ fall before $\tau_1$, at $\tau_1$ and between the two truncation times. For the delayed family we use $(24,36)$, which lies beyond all its change points. 
Under $H_0$ both arms are exponential, so the null correlation and critical value depend only on the pair: $\rho=0.885$ and $b=2.116$ for $(12,24)$, and $\rho=0.956$ and $b=2.064$ for $(24,36)$, against the unadjusted $1.960$. 
Figure~\ref{fig:dunnettsim} compares the three tests over the $60$ scenarios. 
Simulated and calculated rejection probabilities differ by at most $0.009$ for the Dunnett test and $0.008$ for the single-$\tau$ tests (Monte Carlo standard error at most $0.0035$). 
At $\mathrm{HR}=1$ the simulated type I error of the Dunnett test is $0.0246$--$0.0275$ (Monte Carlo standard error $0.0011$). 
Which single-$\tau$ test is better depends on the change point, which is unknown at the design stage. 
The Dunnett test stays close to the better single-$\tau$ test, whereas the worse one can have much lower power. 
At $t_1=11$ and $\mathrm{HR}_2=0.4$, for example, the calculated power is $0.852$ at $\tau_2=36$, $0.827$ for the Dunnett test and $0.359$ at $\tau_1=24$. 
The largest loss of the Dunnett test relative to the better single-$\tau$ test occurs at $t_1=4$ and $\mathrm{HR}_1=0.6$ ($0.541$ against $0.588$).

\subsection{Study 3: design-stage operating characteristics under staggered accrual}
This study asks whether the calculations of Section~\ref{sec:gsd2} reproduce the operating characteristics of the nonparametric analysis. 
Patients enroll uniformly over $A=72$ months, the interim is at $\Tint=54$ months ($75\%$ of accrual) and the final analysis at $\Tfin=A+\tau_2$. 
The scenarios are the $60$ of Study 2 (Table~\ref{tab:sim}), with the same truncation times and $10{,}000$ replicates each; both strategies A and B are evaluated. 
The accrual period is long for two reasons. 
First, the interim must come after month $\tau_2=36$, because before that no patient has been followed up to $\tau_2$ (Remark~\ref{rem:followup}). 
Second, the interim must come well before accrual ends, because otherwise it already holds almost all of the final information, $f_k$ is close to one and the interim and final analyses nearly coincide (see Study 4). 
At $A=72$ and $\Tint=54$, only patients enrolled in the first $\Tint-\tau_2$ months can be followed beyond $\tau_2$ by the interim; they make up $42\%$ of the cohort for $\tau_2=24$ and $25\%$ for $\tau_2=36$. 
About $8$ control patients are expected at risk at $\tau_2=36$, fewer than the working value of 20 (Section~\ref{sec:gsdssize}), yet the interim KM curves fail to reach $\tau_2$ in at most $0.08\%$ of the trials (recorded in Study 4, which has the same design). 
Over the grid, $f_1\in(0.66,0.71)$ and $f_2\in(0.61,0.66)$ with $f_2<f_1$ throughout; $\rho_2$ ranges over $(0.82,0.89)$ in the diminishing family and $(0.95,0.97)$ in the delayed family, and $\rho_1$ lies slightly below $\rho_2$ (Appendix~\ref{app:rhosim}).

A third family, the \emph{partial-null family}, has $H_{01}$ false and $H_{02}$ true and checks the type I error of $H_{02}$. 
The active arm has $\mathrm{HR}_1\in\{0.4,\dots,0.8\}$ on $(0,6]$ and a hazard ratio above one afterwards, chosen so that $\delta(24)=0$, so the survival curves cross (bottom left of Figure~\ref{fig:simsurv}). 
Each of its $5$ scenarios has $40{,}000$ replicates.

\begin{figure}[!tp]
    \centering
    \includegraphics[width=\textwidth]{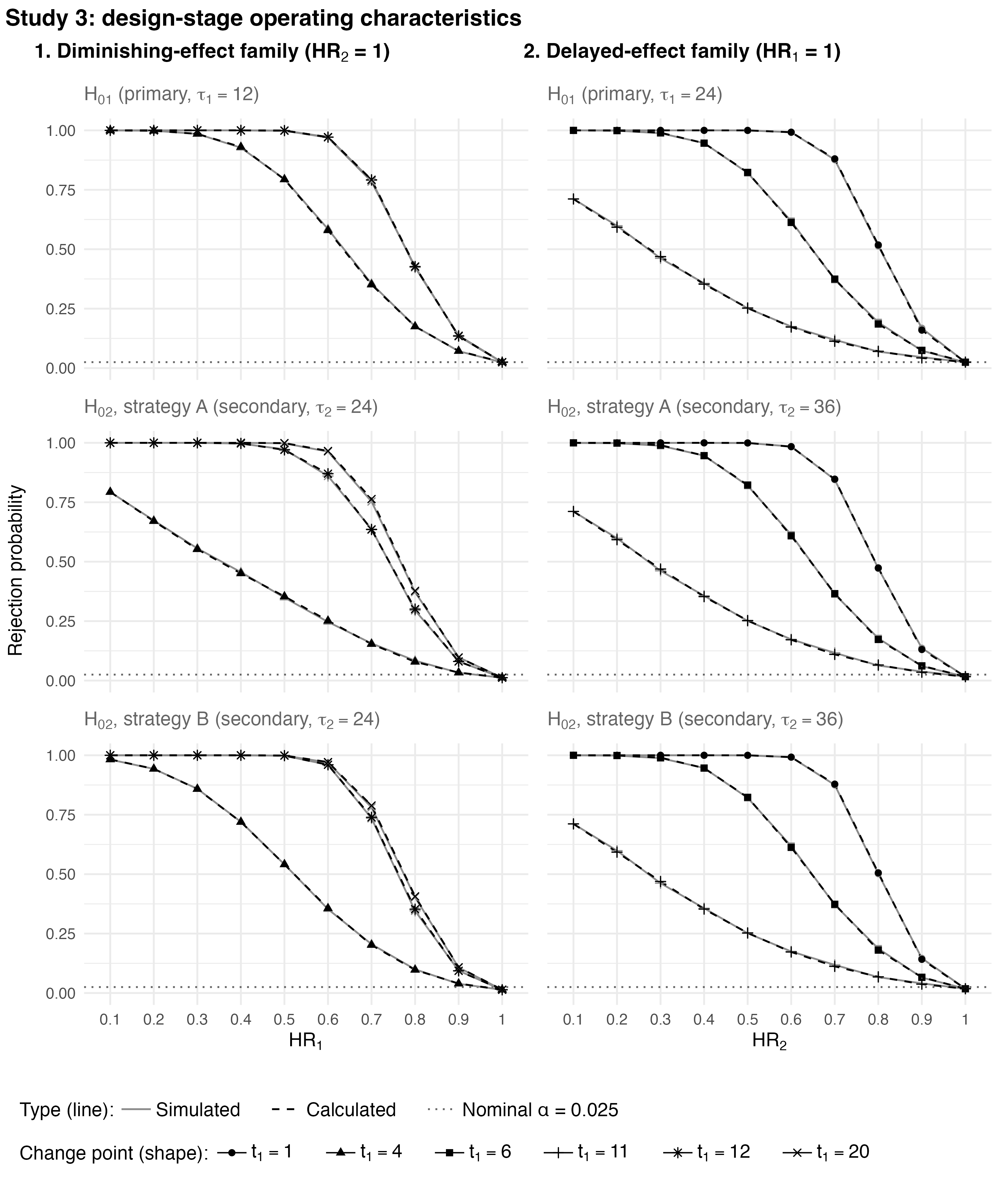}
    \caption{Study 3. Simulated (grey solid) and calculated (black dashed) rejection probabilities of $H_{01}$ (top row) and of $H_{02}$ under strategies A (middle row) and B (bottom row) for the diminishing-effect family (left column, $\tau=(12,24)$) and the delayed-effect family (right column, $\tau=(24,36)$); plotting symbols give the change point $t_1$. Each scenario has $10{,}000$ replicates. The dotted horizontal line marks $\alpha=0.025$.}
    \label{fig:simgsd}
\end{figure}

Figure~\ref{fig:simgsd} compares simulated and calculated rejection probabilities of $H_{01}$ and of $H_{02}$ under both strategies. 
The mean absolute difference between the two is $0.002$, and the largest is $0.010$. 
At $\mathrm{HR}=1$ the type I error of the $H_{01}$ test is $0.024$--$0.025$ (Monte Carlo standard error $0.0016$). 
In the partial-null family, strategy B rejects the true $H_{02}$ with probability $0.024$--$0.026$ (Monte Carlo standard error $0.0008$; calculated $0.024$--$0.025$) and strategy A with probability $0.007$--$0.015$, so both control the type I error of the secondary hypothesis. 
Strategy B uses nearly all of $\alpha$.

The same study illustrates Remark~\ref{rem:events}. 
At $\Tint=54$, $49\%$--$58\%$ of the final events have occurred across the grid, whereas $f_1$ is $0.66$--$0.71$. 
An interim triggered at half of the events would fall between months $48$ and $55$ and deliver $f_1$ anywhere from $0.59$ to $0.72$. 
The value it delivers depends on the unknown shape of the treatment effect.

\subsection{Study 4: analysis-stage estimation}
This study re-runs the $60$ scenarios of Study 3, replacing every design-stage ingredient by what the analyst can compute at the analysis stage (Section~\ref{sec:gsdest}). 
The test statistics use Greenwood plug-in variances. 
The projection $\hat\bV_2^*$ is computed once per family from a fixed design alternative ($\mathrm{HR}_1=0.7$ at $t_1=12$ in the diminishing family, $\mathrm{HR}_2=0.7$ at $t_1=6$ in the delayed family) and is therefore misspecified in every other scenario. 
In each replicate the interim boundary is the O'Brien--Fleming boundary at the projected $\hat f_k^*$, and the final boundary solves \eqref{eq:finalbound} with the observed $\hat f_k$. 
The partial-null family is re-run in the same way with $40{,}000$ replicates, using the projection of the diminishing family, which shares its truncation times.

We compare the simulation with two calculated references. 
The \emph{procedure reference} is the operating characteristic of the procedure actually used: boundaries evaluated under the true joint distribution \eqref{eq:Zdist}, with the interim boundary at the large-sample limit of $\hat f_k^*$, namely $\bV^*_{2,kk}/\bV_{1,kk}$, and the final boundary from \eqref{eq:finalbound} at the true $f_k$. 
The gap between simulation and this reference measures the cost of estimation. 
The \emph{true-$f_k$ reference} is the correctly specified design, with O'Brien--Fleming boundaries at the true $f_k$. 
The gap between the two references measures the effect of the projection alone.

\begin{figure}[!tp]
    \centering
    \includegraphics[width=\textwidth]{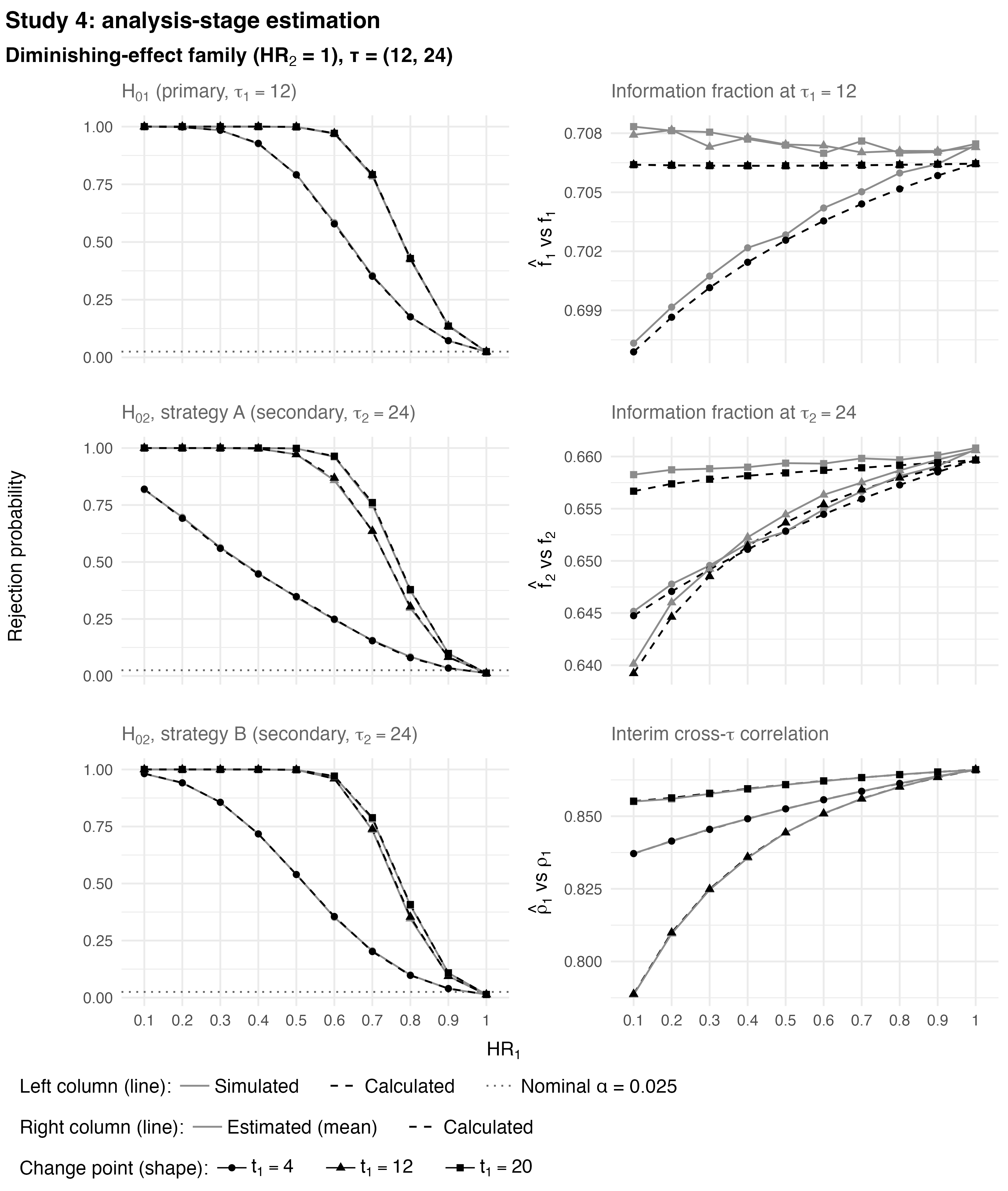}
    \caption{Study 4, diminishing-effect family, $\tau=(12,24)$. Left column: rejection probabilities of $H_{01}$ (top) and of $H_{02}$ under strategies A (middle) and B (bottom). Grey solid lines show the group sequential design run on estimated quantities (Greenwood plug-in statistics, interim boundary at the projected $\hat f_k^*$ from a fixed design alternative, final boundary from the observed $\hat f_k$); black dashed lines show the calculated operating characteristics of the same procedure (interim boundary at the large-sample limit of $\hat f_k^*$, final boundary at the true $f_k$). The gap between the two is the estimation error. Right column: mean observed $\hat f_1$ (top) and $\hat f_2$ (middle) and mean estimated interim correlation $\hat\rho_1$ (bottom), grey solid, against their true values, black dashed; the vertical axes of this column span narrow ranges. Plotting symbols give the change point $t_1$.}
    \label{fig:simest}
\end{figure}

\begin{figure}[!tp]
    \centering
    \includegraphics[width=\textwidth]{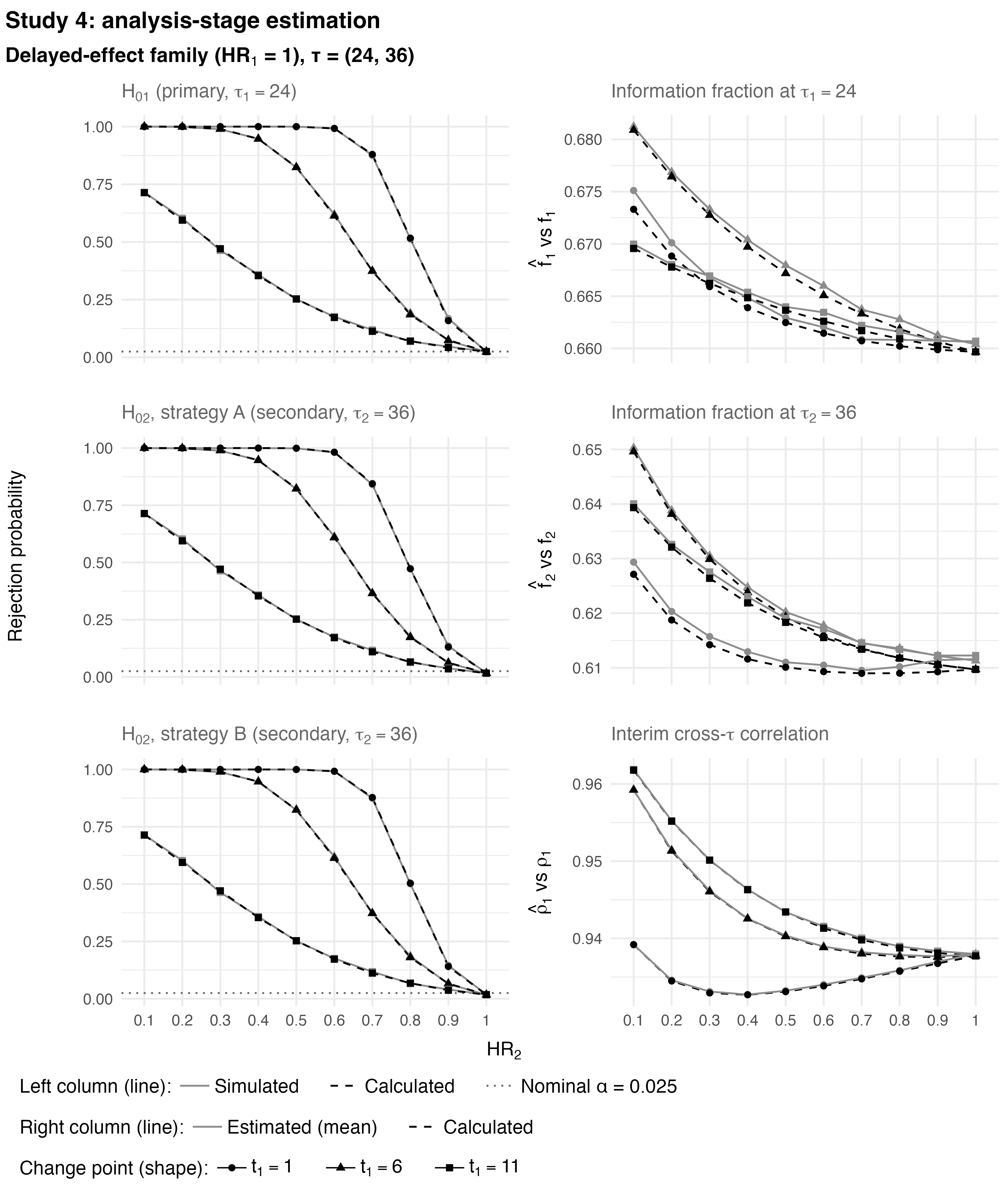}
    \caption{Study 4, delayed-effect family, $\tau=(24,36)$, with $\mathrm{HR}_2$ on the horizontal axis. Layout as in Figure~\ref{fig:simest}.}
    \label{fig:simest2}
\end{figure}

Estimating the joint distribution has no detectable effect (Figures~\ref{fig:simest} and~\ref{fig:simest2}). 
The simulated rejection probabilities differ from the procedure reference by at most $0.011$ (Monte Carlo standard error at most $0.005$). 
At $\mathrm{HR}=1$ the type I error of the $H_{01}$ test is $0.024$--$0.025$, and that of strategies A and B for $H_{02}$ is $0.012$--$0.017$ and $0.013$--$0.018$. 
In the partial-null family, strategy B rejects the true $H_{02}$ with probability $0.024$--$0.026$ and strategy A with $0.011$--$0.016$. 
The gap between the two references shows the effect of the projection. 
Where the true effect is much stronger than the design alternative, the projection overstates the information fraction, by up to $0.41$ at $\mathrm{HR}_1=0.1$. 
More $\alpha$ is then spent at the interim, so the trial stops there more often than under the true $f_k$. 
In most such scenarios power is already close to one and the shift is invisible; it is visible only for strategy A at $t_1=4$ and $\mathrm{HR}_1\le0.2$, where the procedure reference lies above the true-$f_k$ reference. 
At $\mathrm{HR}_1=0.1$, for example, the procedure reference gives $0.820$ and the true-$f_k$ reference $0.793$; the simulation gives $0.817$, in line with the procedure reference. 
The plug-in estimates are accurate: the mean $\hat f_k$ and the mean estimated correlations agree closely with their true values (right columns of Figures~\ref{fig:simest} and~\ref{fig:simest2}). 
An interim KM curve fails to reach $\tau_2$ in at most $0.08\%$ of replicates, and the positive-semidefiniteness safeguard is needed only in these replicates. 
Interim timing matters for the safeguard: with the interim at the end of a $48$-month accrual period ($A=\Tint=48$), $f_1=0.92$--$0.93$ in the diminishing family, the boundaries nearly coincide ($2.09$ and $2.02$) and $\hat\bV_1-\hat\bV_2$ is close to singular. 
The interim was therefore placed at $75\%$ of accrual, where $f_1\approx0.70$ and the boundaries are $2.39$ and $2.01$.


\subsection{Study 5: non-uniform accrual}\label{sec:simaccrual}
Enrollment times are drawn from three patterns on $(0,A)$: uniform (the design assumption), ramp-up (enrollment speeds up) with distribution function $(s/A)^2$, and front-loaded (enrollment slows down) with distribution function $1-(1-s/A)^2$. 
The ramp-up pattern corresponds to the gradually increasing accrual under which Li et al.\ \cite{li2025group} report type I error inflation. 
By $\Tint=54$ the patterns have enrolled $75\%$, $56\%$ and $94\%$ of the cohort. 
The true information fractions therefore differ from the design values: at $\tau_1$, $0.43$--$0.50$ under ramp-up and $0.88$--$0.91$ under front-loaded accrual, against design values of $0.66$--$0.71$. 
From the scenarios of Study 3 we keep one change point per family ($t_1=12$ in the diminishing family, $t_1=6$ in the delayed family) and $\mathrm{HR}\in\{0.4,0.6,0.8,1\}$, giving $8$ scenarios; each is run under all three accrual patterns, and each of these $24$ cells has $100{,}000$ replicates. 
Every replicate is analyzed twice on the same data. 
The \emph{design-based analysis} fixes the boundaries at the design stage, from the uniform-accrual $f_k$ under the design alternative of Study 4. 
The \emph{analysis-stage procedure} is that of Study 4: its final boundary uses the estimated $\hat f_k$. 
Since the final analysis is at the saturation point, dropout is the only source of censoring there under every pattern, so $\hat\bV_2^*$ depends on the design alternative but not on the accrual pattern.

For the design-based analysis, the effect of misspecification agrees with the calculation. 
Calculated under the true $f_k$ of each pattern, the type I error of $H_{01}$ with the design boundaries is $0.0268$--$0.0269$ under ramp-up and $0.0228$--$0.0231$ under front-loaded accrual. 
The simulated values are $0.0271$--$0.0277$ and $0.0231$--$0.0233$ (Monte Carlo standard error $0.0005$). 
Over all cells, simulated and calculated rejection probabilities differ by at most $0.005$ for $H_{01}$ and strategy B, and also for strategy A except in the cells discussed below. 
Under uniform accrual the type I error is $0.0258$--$0.0263$, the small finite-sample excess of the Wald-type test seen in Study~1. 
Under ramp-up accrual the interim carries less information than planned, so the design $f_k$ are too large, the interim boundary is too low and the type I error is inflated. 
This is the direction of the inflation reported by Li et al.\ \cite{li2025group}. 
Under front-loaded accrual the interim carries more information than planned and the test is conservative.

\begin{figure}[!tp]
    \centering
    \includegraphics[width=\textwidth]{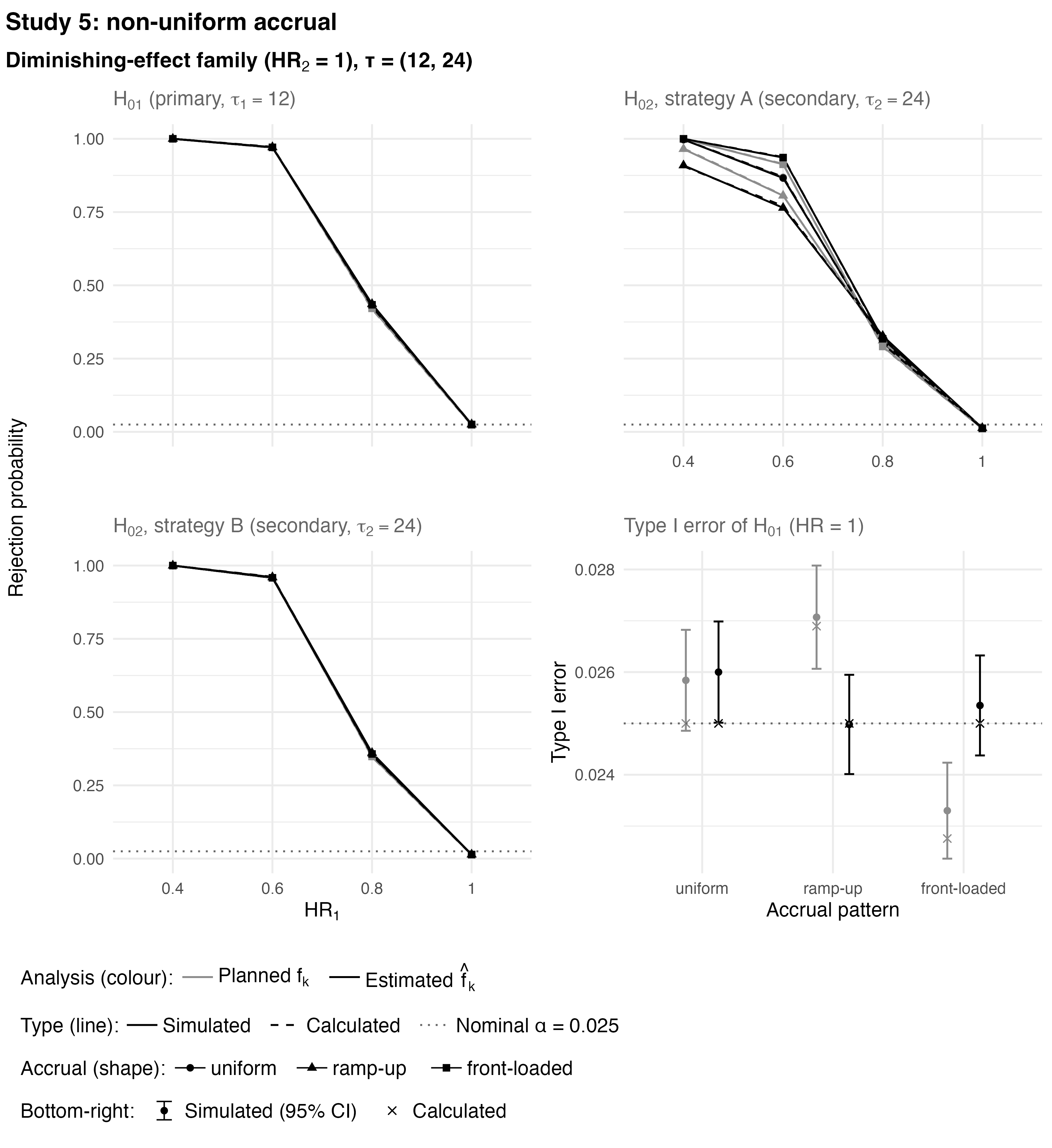}
    \caption{Study 5, diminishing-effect family, $\tau=(12,24)$; the design assumes uniform accrual. Top-left, top-right and bottom-left panels: rejection probabilities of $H_{01}$ and of $H_{02}$ under strategies A and B against $\mathrm{HR}_1$, under uniform, ramp-up and front-loaded accrual (plotting symbols). Grey lines show the design-based analysis, with the planned $f_k$, and black lines the analysis-stage procedure, with $\hat f_k$ estimated in each replicate. Solid lines are simulated values, and dashed lines are calculated values under the true information fractions of each accrual pattern. Bottom-right panel: type I error of $H_{01}$ ($\mathrm{HR}=1$) by accrual pattern, simulated (points, with $95\%$ binomial intervals from $100{,}000$ replicates) and calculated (crosses). The design-based analysis is anticonservative under ramp-up and conservative under front-loaded accrual, whereas the analysis-stage procedure stays close to $\alpha$. The dotted horizontal lines mark $\alpha=0.025$.}
    \label{fig:simaccrual}
\end{figure}

\begin{figure}[!tp]
    \centering
    \includegraphics[width=\textwidth]{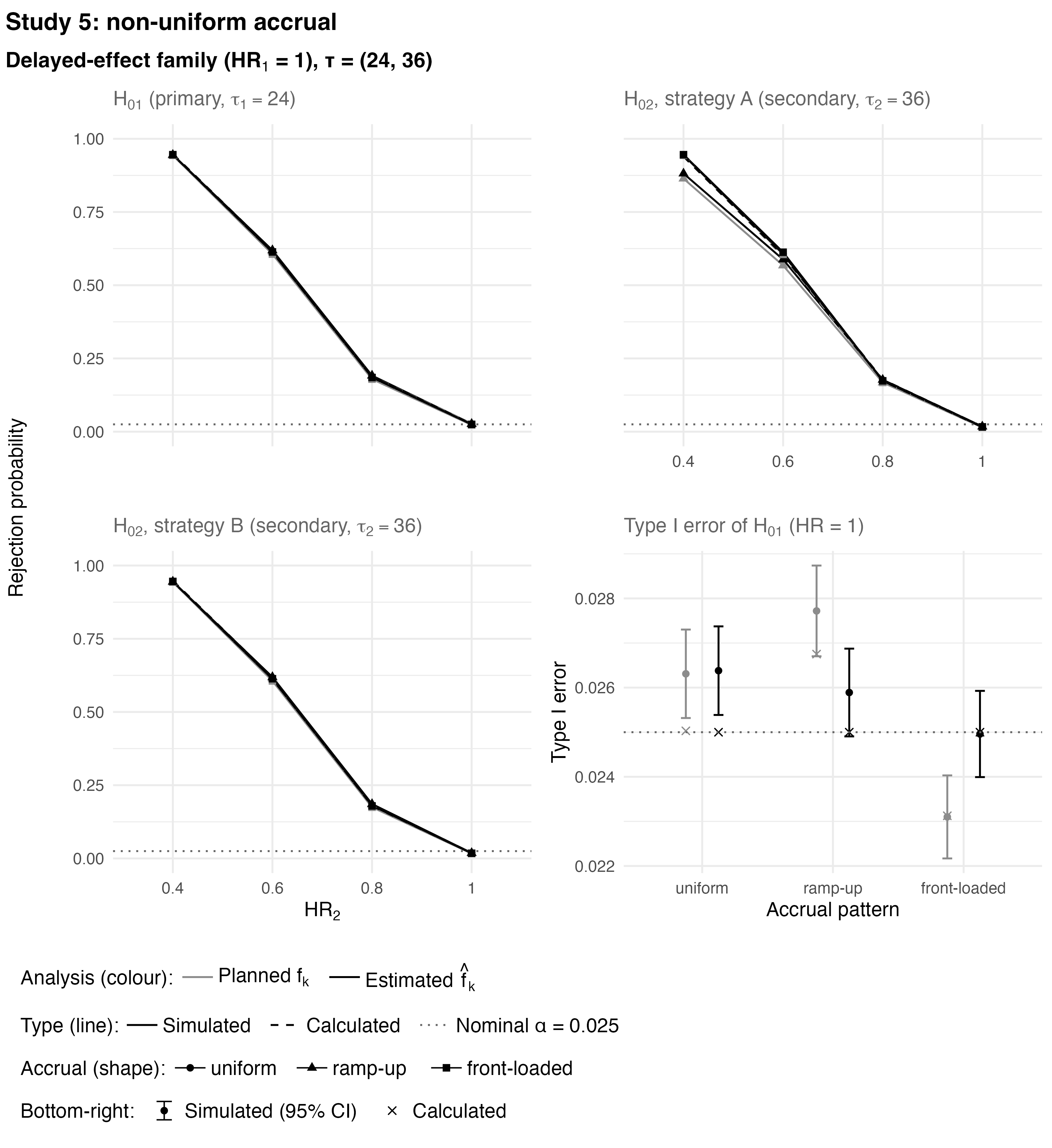}
    \caption{Study 5, delayed-effect family, $\tau=(24,36)$, with $\mathrm{HR}_2$ on the horizontal axis. Layout as in Figure~\ref{fig:simaccrual}.}
    \label{fig:simaccrual2}
\end{figure}

The analysis-stage procedure avoids these deviations. 
The mean observed $\hat f_k$ matches the true $f_k$ of each pattern, whereas the projected $\hat f_k^*$, which only sets the interim $\alpha$, can miss it by up to $0.15$. 
The type I error of the $H_{01}$ test is $0.025$--$0.026$ under all three patterns. 
For all three tests, power matches the value calculated under the true information fractions, apart from strategy A in the cells discussed next (Figures~\ref{fig:simaccrual} and~\ref{fig:simaccrual2}).

Re-estimation cannot fix one problem, because it comes from the estimability constraint and not from the information fractions. 
In the delayed family the interim at $\Tint=54$ requires KM curves defined on $[0,36]$, hence patients who enrolled before month $18$ and are still under observation at study time $36$. 
Under uniform accrual there are many, and the interim KM curves fail to reach $\tau_2$ in at most $0.06\%$ of replicates. 
Under ramp-up accrual only $6\%$ of the cohort enrolls in the first $18$ months, dropout thins this group further, and the failure rate rises to $14$--$26\%$. 
In those replicates $H_{02}$ cannot be tested at the interim and the trial continues to the final analysis. 
At $\mathrm{HR}_2=0.4$, strategy A then rejects $H_{02}$ with simulated probability $0.881$ in the analysis-stage procedure and $0.864$ in the design-based analysis, against calculated values of about $0.94$; strategy B is almost unaffected.


%---------------------------------------------------------------------
\section{Further case study results}\label{app:case}
\begin{figure}[!tp]
    \centering
    \includegraphics[width=\textwidth]{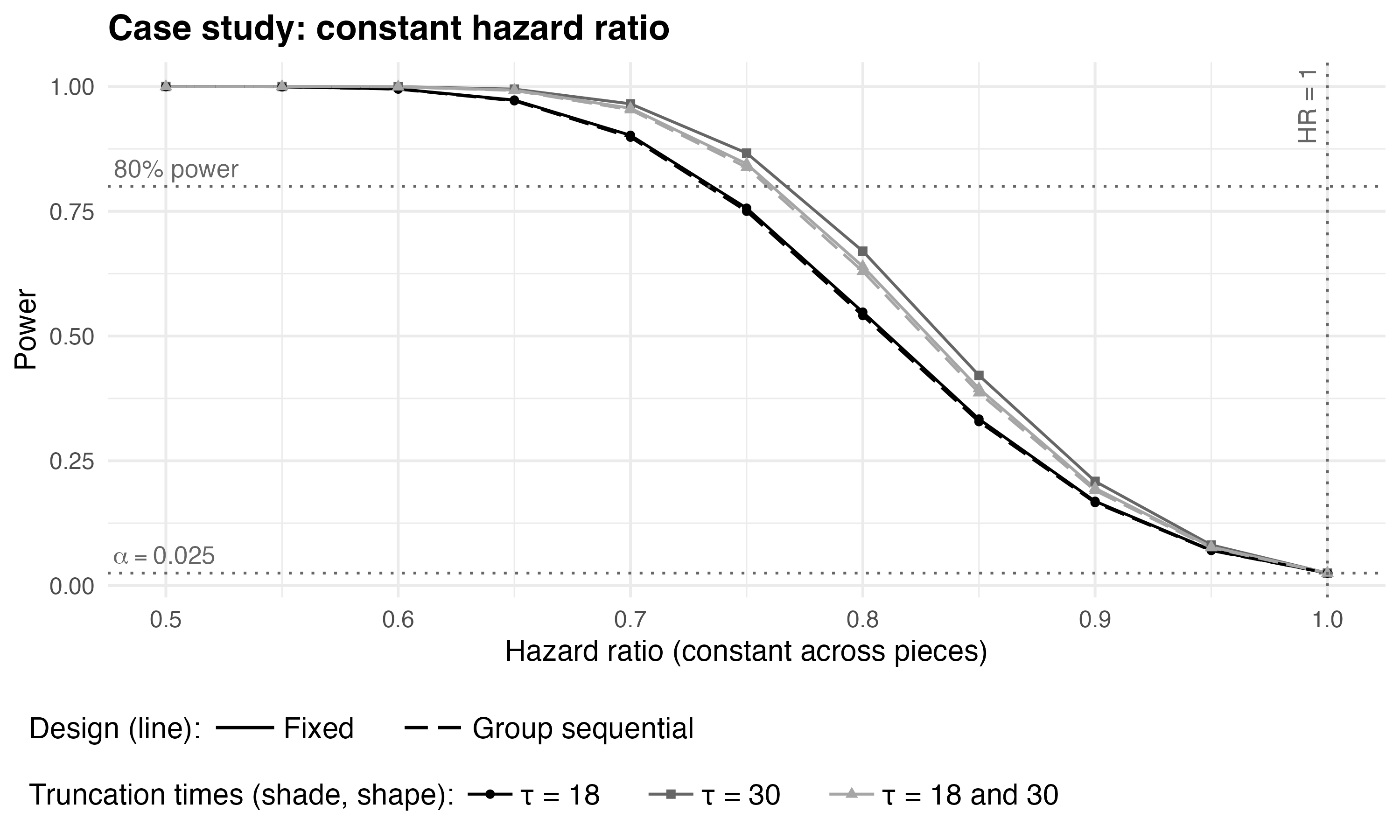}
    \caption{Case study: power at $N=700$ when a constant hazard ratio on all three pieces replaces the piecewise benefit. Line types, shades and plotting symbols as in Figure~\ref{fig:exN}. The horizontal dotted lines mark $80\%$ power and $\alpha=0.025$, and the vertical dotted line marks $\mathrm{HR}=1$, where all designs return $\alpha$ by construction.}
    \label{fig:exhr}
\end{figure}

\begin{figure}[!tp]
    \centering
    \includegraphics[width=\textwidth]{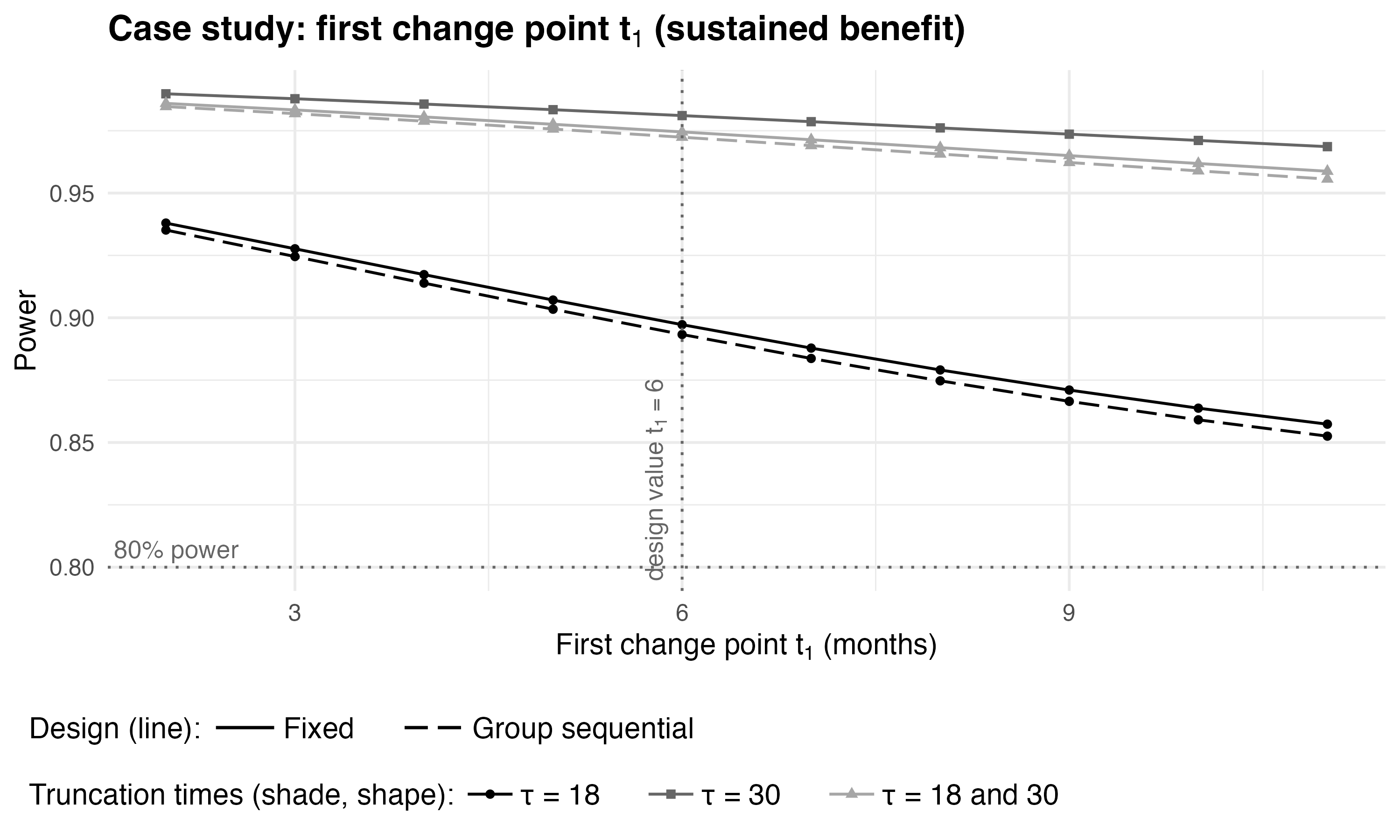}
    \caption{Case study: power at $N=700$ in the sustained scenario as the first change point $t_1$ moves from 2 to 11 months, with hazard ratios $(0.73,0.67,0.62)$ and $t_2=12$ fixed. Line types, shades and plotting symbols as in Figure~\ref{fig:exN}. The vertical dotted line marks the design value $t_1=6$ and the horizontal dotted line $80\%$ power.}
    \label{fig:ext1}
\end{figure}

Figure~\ref{fig:exhr} replaces the piecewise benefit of the case study by a constant hazard ratio on all three pieces. 
Under proportional hazards the benefit accumulates with time, so $\tau_2$ is the better single choice throughout. 
D2 stays close to it and above D1 at $\tau_1$ at every hazard ratio. 
At $\mathrm{HR}=0.80$, for example, the power is $0.670$ at $\tau_2$, $0.639$ for D2 and $0.548$ at $\tau_1$. 
At $\mathrm{HR}=1$ the calculated power of every design equals $\alpha$ by construction, so this figure cannot check the type I error; the simulation check below does. 
Figure~\ref{fig:ext1} moves the first change point over $t_1\in\{2,\dots,11\}$ in the sustained scenario. 
Power decreases smoothly, from $0.938$ to $0.857$ for D1 at $\tau_1$ and from $0.986$ to $0.959$ for D2, and the ordering of the designs is unchanged.

\paragraph{Simulation check.}
We simulated the trial $20{,}000$ times under $H_0$ and under each scenario at $N=700$, with staggered accrual, dropout, the interim at 24 months testing $\tau_1$ only, the final analysis at 48 months, Greenwood-type variances and the boundaries of Section~\ref{sec:case}. 
The KM curves reach $\tau_1$ at the interim and $\tau_2$ at the final analysis in every simulated trial. 
Under a sustained benefit the simulated rejection probabilities agree with Table~\ref{tab:case} to within Monte Carlo error: $0.892$ for D3 (calculated $0.893$), $0.973$ for D4 ($0.972$), $0.382$ for strategy A ($0.386$) and $0.892$ for strategy B ($0.893$). 
Under a waning benefit they lie slightly below the calculated values: $0.812$ for D1 at $\tau_1$ (calculated $0.820$), $0.807$ for D3 ($0.815$), $0.774$ for D4 ($0.782$) and $0.233$ for strategy A ($0.242$), with a Monte Carlo standard error of $0.003$. 
Under $H_0$ the simulated type I error is $0.027$ for each of D1--D4, against the nominal $0.025$ (Monte Carlo standard error $0.001$). 
The fixed single-$\tau$ tests show the same small excess, so it comes from the Wald-type test and not from the group sequential design.


%---------------------------------------------------------------------
\section{Closed form of the cross-\texorpdfstring{$\tau$}{tau} correlations}\label{app:rho}
This appendix derives the cross-$\tau$ correlations $\rho_1$ and $\rho_2$ of \eqref{eq:Zdist} in closed form under the PE model and explains why they differ.
Both follow from the covariance kernel $\gamma$ of \eqref{eq:gamma} and differ only through the censoring survival function $G_T$ of \eqref{eq:Gaccrual}.
We therefore evaluate $\gamma$ at a general calendar time $T$ and then set $T$ to $T_1$ and $T_2$.

\subsection{The arm-wise covariance at calendar time \texorpdfstring{$T$}{T}}
Consider one arm with hazard $\lambda_i>0$ on $(t_{i-1},t_i]$, $i=1,2,\dots$, where $t_0=0$, the last piece is unbounded, and $M_{i-1}=S(t_{i-1})$ as in Section~\ref{sec:fixed}; the piece index is $i$ here because $j$ and $k$ index the truncation times.
For $\tau_j\le\tau_k<T$, the kernel \eqref{eq:gamma} under $G_T$ is
\begin{equation}
    \gamma(\tau_j,\tau_k;T)=\int_0^{\tau_j}\frac{q(w,\tau_j)\,q(w,\tau_k)}{S(w)G_T(w)}\,\lambda(w)\,\dd w ,
    \label{eq:gammaT}
\end{equation}
and $\gamma(\tau,\tau;T)=\sigma^2(\tau;T)$.
Three steps reduce \eqref{eq:gammaT} to exponentials and the exponential integral.

First, $q$ is affine in $S$ on each piece.
For $w\in(t_{i-1},t_i]$, \eqref{eq:thetaK} gives $\theta(w)=\theta(t_{i-1})+\{M_{i-1}-S(w)\}/\lambda_i$, so that for $w\le\tau$
\begin{equation}
    q(w,\tau)=\theta(\tau)-\theta(w)=\frac{S(w)}{\lambda_i}+b_i(\tau),\qquad b_i(\tau)=\theta(\tau)-\theta(t_{i-1})-\frac{M_{i-1}}{\lambda_i},
    \label{eq:qaffine}
\end{equation}
where $b_i(\tau)$ is constant on the piece.
This is \eqref{eq:qK} written with a single constant.

Second, on each piece the integrand of \eqref{eq:gammaT} is a sum of three exponentials divided by $\omega_T$.
On piece $i$ we write $S(w)=m_ie^{-\lambda_iw}$ with $m_i=M_{i-1}e^{\lambda_it_{i-1}}$, and \eqref{eq:Gaccrual} gives $1/G_T(w)=e^{\eta w}/\omega_T(w)$.
Substituting \eqref{eq:qaffine} yields
\begin{equation*}
    \frac{\lambda_i\,q(w,\tau_j)\,q(w,\tau_k)}{S(w)\,G_T(w)}=\sum_{s=-1}^{1}\zeta_{i,s}\,\frac{e^{(\eta+s\lambda_i)w}}{\omega_T(w)},
\end{equation*}
with $\zeta_{i,-1}=m_i/\lambda_i$, $\zeta_{i,0}=b_i(\tau_j)+b_i(\tau_k)$ and $\zeta_{i,1}=\lambda_ib_i(\tau_j)b_i(\tau_k)/m_i$.
Hence
\begin{equation}
    \gamma(\tau_j,\tau_k;T)=\sum_{i:\,t_{i-1}<\tau_j}\ \sum_{s=-1}^{1}\zeta_{i,s}\,J_T\bigl(\eta+s\lambda_i;\,t_{i-1},\,t_i\wedge\tau_j\bigr),
    \quad J_T(\beta;w_0,w_1)=\int_{w_0}^{w_1}\frac{e^{\beta w}}{\omega_T(w)}\,\dd w .
    \label{eq:gammasum}
\end{equation}

Third, $J_T$ has a closed form.
By \eqref{eq:Gaccrual}, $1/\omega_T(w)=1$ for $w\le T-A$ and $1/\omega_T(w)=A/(T-w)$ for $\max(T-A,0)<w<T$.
Let $v=\min\{\max(w_0,T-A),w_1\}$ be the kink of $\omega_T$ within $[w_0,w_1]$.
The substitution $x=T-w$ then gives, for $\beta\ne0$,
\begin{equation}
    J_T(\beta;w_0,w_1)=\frac{e^{\beta v}-e^{\beta w_0}}{\beta}+A\,e^{\beta T}\bigl[\mathrm{Ei}\{-\beta(T-v)\}-\mathrm{Ei}\{-\beta(T-w_1)\}\bigr],
    \label{eq:Jclosed}
\end{equation}
where $\mathrm{Ei}(x)=\int_{-\infty}^{x}e^{u}u^{-1}\,\dd u$ (a principal value for $x>0$) is the exponential integral.
For $\beta=0$ the two terms reduce to $v-w_0$ and $A\log\{(T-v)/(T-w_1)\}$.
The second term vanishes when $w_1\le T-A$, and it is finite because $w_1\le\tau_j \le \tau_k <T$ (Remark~\ref{rem:followup}).

\subsection{The interim and final correlations}
Summing \eqref{eq:gammasum} over the two arms gives $V_l(\tau_j,\tau_k)$ of Section~\ref{sec:gsd2}, that is \eqref{eq:Vjk} with $\gamma$ evaluated under $G_{T_l}$, and the cross-$\tau$ correlation $\rho_l$ at look $l$ is \eqref{eq:rho} with $V_l$ in place of $V$.
The two looks differ only in where the kink $T_l-A$ of $\omega_{T_l}$ falls.
At the final analysis, $T_2\ge A+\tau_2$ places the kink beyond $\tau_2$, so every Ei term vanishes; $\rho_2$ then consists of exponentials alone and equals the fixed-design correlation $\rho_{12}$ of \eqref{eq:rho} under exponential dropout.
At an informative interim, $T_1<A+\tau_2$ (Remark~\ref{rem:followup}) places the kink $T_1-A$ below $\tau_2$, and every piece beyond $\max(T_1-A,0)$ contributes Ei terms to $\rho_1$; when $T_1<A$, as in all our examples, this is every piece.
The sample size cancels in $\rho_l$, so both correlations depend on the allocation ratio but not on $n$.
The script \texttt{sim\_cross\_tau\_rho.R} implements \eqref{eq:gammasum} and \eqref{eq:Jclosed} and agrees with numerical integration of \eqref{eq:gammaT} to a relative error below $10^{-12}$ in all scenarios of Appendix~\ref{app:rhosim}.

\subsection{Why the two correlations differ}
For $T_2\ge A+\tau_2$ we have $G_{T_1}=\omega_{T_1}G_{T_2}$ on $[0,\tau_2]$, so the interim and final integrands of \eqref{eq:gammaT} differ only by the factor $h(w)=1/\omega_{T_1}(w)$, which equals one for $w\le T_1-A$ and increases strictly after it.
To see how this factor acts on $\rho_l$, we split $V_l(\tau_2)$ into the part $V_l^{\circ}(\tau_2)$ that accrues on $[0,\tau_1]$ and the remainder that accrues on $(\tau_1,\tau_2]$.
This split factorizes the correlation as
\begin{equation}
    \rho_l=\psi_l\,\nu_l^{1/2},\qquad
    \psi_l=\frac{V_l(\tau_1,\tau_2)}{\{V_l(\tau_1)\,V_l^{\circ}(\tau_2)\}^{1/2}},\qquad
    \nu_l=\frac{V_l^{\circ}(\tau_2)}{V_l(\tau_2)} .
    \label{eq:rhofactor}
\end{equation}
The factor $\nu_l$ is the share of $\var\{\hat\delta_l(\tau_2)\}$ that accrues on $[0,\tau_1]$.
The factor $\psi_l$ involves integrals over $[0,\tau_1]$ only and measures how closely $q(\cdot,\tau_1)$ and $q(\cdot,\tau_2)$ agree on that interval; by the Cauchy--Schwarz inequality, $\psi_l\le1$.

\begin{proposition}\label{prop:rho}
Let accrual be uniform on $(0,A)$ with dropout independent of entry, let $\lambda_i>0$ for all pieces in both arms, and let $\tau_2<T_1<A+\tau_2\le T_2$. Then $\nu_1<\nu_2$. If, in addition, $T_1\ge A+\tau_1$, then $\psi_1=\psi_2$ and hence $\rho_1<\rho_2$.
\end{proposition}
\begin{proof}
Let $g(w)$ be the final-analysis integrand of $V_2(\tau_2)$, summed over the two arms; $g>0$ on $[0,\tau_2)$ because $\lambda_i>0$ and $q(w,\tau_2)>0$ there.
Let $P_l$ and $Q_l$ be the integrals of the integrand of $V_l(\tau_2)$ over $[0,\tau_1]$ and $(\tau_1,\tau_2]$, so that $\nu_l=1/(1+Q_l/P_l)$.
The interim integrand is $hg$, and $h$ is non-decreasing, so $P_1\le h(\tau_1)P_2$.
On $(\tau_1,\tau_2]$, $h(w)\ge h(\tau_1)$, with strict inequality on $(\max(\tau_1,T_1-A),\tau_2]$, an interval of positive length because $T_1-A<\tau_2$; hence $Q_1>h(\tau_1)Q_2$.
Together these bounds give $Q_1/P_1>Q_2/P_2$, and thus $\nu_1<\nu_2$.
If $T_1\ge A+\tau_1$, then $h\equiv1$ on $[0,\tau_1]$, the three integrals in $\psi_l$ coincide at the two looks, and $\psi_1=\psi_2$.
\end{proof}

\noindent Proposition~\ref{prop:rho} formalizes property 2 of Section~\ref{sec:gsd2}: the interim loses relatively more information on $(\tau_1,\tau_2]$ than on $[0,\tau_1]$, and this loss lowers the share $\nu_1$.
For an interim with $T_1<A+\tau_1$, $h$ also varies on $[0,\tau_1]$.
It then shifts weight towards $\tau_1$, where $q(w,\tau_1)$ vanishes but $q(w,\tau_2)$ does not, and $\psi_1$ may differ from $\psi_2$.
We have not proved an ordering of $\psi_1$ and $\psi_2$ in general.
In all $60$ scenarios of Study~3 (Appendix~\ref{app:sim}), however, $\psi_1<\psi_2$, so both factors lower $\rho_1$; the share factor $\nu_l$ accounts for $60\%$--$86\%$ of the gap $\log\rho_2-\log\rho_1$, and $\psi_l$ for the remainder.

%---------------------------------------------------------------------
\section{Simulation: the interim and final cross-\texorpdfstring{$\tau$}{tau} correlations}\label{app:rhosim}
This simulation checks the closed form of Appendix~\ref{app:rho} and shows how the gap between $\rho_1$ and $\rho_2$ depends on the timing of the interim.
It keeps the design of Study~3 in Appendix~\ref{app:sim}: exponential control survival with a median of 12 months, $n_a=n_c=350$, uniform accrual over $A=72$ months and dropout at $10\%$ per year.
Each scenario family contributes a null and an alternative scenario: the diminishing family with $t_1=12$, $\tau=(12,24)$ and $\mathrm{HR}_1\in\{1,0.5\}$, and the delayed family with $t_1=6$, $\tau=(24,36)$ and $\mathrm{HR}_2\in\{1,0.5\}$.
The interim time $\Tint=T_1$ runs in steps of six months from 36 to 96 months in the diminishing family and from 54 to 108 months in the delayed one.
Each grid thus starts above $\tau_2$ and ends at the saturation point $A+\tau_2$, the informative range of Remark~\ref{rem:followup} for $\tau_2$.
Each replicate simulates one trial and computes the KM-based RMST differences at $\tau_1$ and $\tau_2$ at every $\Tint$ of the grid and at $\Tfin=A+\tau_2$.
The empirical correlation of these differences across $10^5$ replicates estimates $\rho_1$ and $\rho_2$ with a standard error of at most $0.0010$.
Replicates in which a KM curve does not reach $\tau_2$ are excluded; they occur only at the one or two earliest interim times of each family, in at most 67 of the $10^5$ replicates.

\begin{figure}[!tp]
    \centering
    \includegraphics[width=\textwidth,height=0.72\textheight,keepaspectratio]{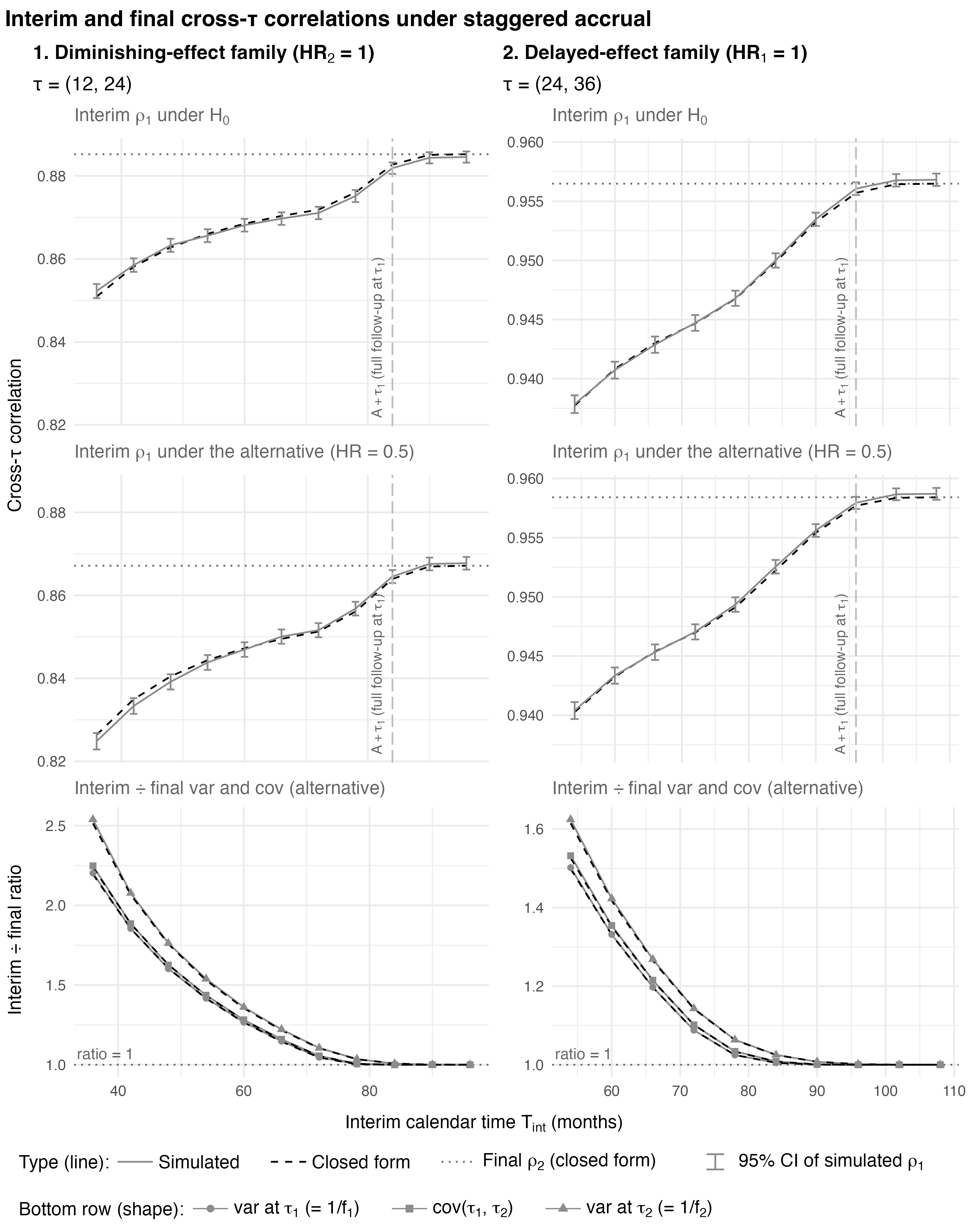}
    \caption{Interim and final cross-$\tau$ correlations (Appendix~\ref{app:rhosim}) for the diminishing-effect family (left column, $\tau=(12,24)$) and the delayed-effect family (right column, $\tau=(24,36)$). Top and middle rows: the interim correlation $\rho_1$ as a function of the interim time $\Tint$ under the null (top) and the alternative with hazard ratio $0.5$ (middle); the two panels of a column share the vertical axis. The dashed black line is the closed form, and the solid grey line is the empirical correlation of the interim KM-based RMST differences, with $95\%$ Fisher-$z$ intervals ($10^5$ replicates). The horizontal dotted line marks the final correlation $\rho_2$, and the vertical long-dashed line marks $\Tint=A+\tau_1$, from which every patient is followed up to $\tau_1$. Bottom row: ratio of the interim to the final variance at $\tau_1$ ($1/f_1$, circles), covariance (squares), and variance at $\tau_2$ ($1/f_2$, triangles) under the alternative, analytic (dashed) and simulated (solid grey); the dotted line marks a ratio of one.}
    \label{fig:rhosim}
\end{figure}

The top and middle rows of Figure~\ref{fig:rhosim} compare the empirical correlations with the closed form, under the null (top) and the alternative (middle).
The two agree within $0.002$, and the closed-form $\rho_1$ lies within the $95\%$ Fisher-$z$ interval at all 42 interim times.
The mean Greenwood plug-in estimate $\hat\rho_1$ of Section~\ref{sec:gsdest} agrees with the closed form to three decimals.
The gap $\rho_2-\rho_1$ is largest for an interim just above $\tau_2$: $0.034$ under the null and $0.041$ under the alternative at $\Tint=36$ in the diminishing family, and $0.019$ and $0.018$ at $\Tint=54$ in the delayed family.
The gap shrinks as $\Tint$ increases, is at most $0.0032$ at $\Tint=A+\tau_1$, and vanishes at $\Tint=A+\tau_2$.

The gap does not shrink at a constant rate.
In both families, the slope of $\rho_1$ in $\Tint$ decreases until accrual ends at $\Tint=A=72$, then increases to a peak before $\Tint=A+\tau_1$, and then decreases to zero at $\Tint=A+\tau_2$.
In the diminishing family under the alternative, for example, the slope falls from about $1.8\times10^{-3}$ per month at $\Tint=36$ to $0.3\times10^{-3}$ near $\Tint=72$, peaks at $1.4\times10^{-3}$ at $\Tint\approx81$, and returns to zero at $\Tint=96$.

This pattern follows from how one additional month changes the fraction $\omega_{\Tint}(w)$ of \eqref{eq:Gaccrual}.
The interim and final integrands differ only by the factor $h=1/\omega_{\Tint}$ (Appendix~\ref{app:rho}), so $\rho_1=\rho_2$ when $\omega_{\Tint}$ is constant on $[0,\tau_2]$, and $\rho_1$ approaches $\rho_2$ as $\omega_{\Tint}$ becomes flatter there.
During accrual ($\Tint<A$), $\omega_{\Tint}(w)=(\Tint-w)/A$, and one more month raises it by $1/A$ at every $w$.
The relative gain $1/(\Tint-w)$ is larger at $w=\tau_2$ than at $w=0$, so $\omega_{\Tint}$ becomes flatter and $\rho_1$ rises.
The difference between these two relative gains, $\tau_2/\{\Tint(\Tint-\tau_2)\}$, decreases in $\Tint$, however, so each month flattens $\omega_{\Tint}$ less than the month before, and the slope of $\rho_1$ decreases.
After accrual ($\Tint\ge A$), no patients enter, and $\omega_{\Tint}(w)=1$ for $w\le\Tint-A$.
One more month then raises $\omega_{\Tint}$ only on $(\Tint-A,\tau_2]$, that is, only at follow-up times that some patients have not yet reached.
Because the interval $[0,\Tint-A]$, which gains nothing, grows with $\Tint$, the gain concentrates on long follow-up, and the slope of $\rho_1$ increases.
The slope is continuous at $\Tint=A$ but stops decreasing there.
The increase stops once little of the gap remains.
For $\Tint\ge A+\tau_1$, $\omega_{\Tint}\equiv1$ on $[0,\tau_1]$, so $\psi_1=\psi_2$ by Proposition~\ref{prop:rho}, and only the deficit on $(\Tint-A,\tau_2]$ keeps $\nu_1$ below $\nu_2$.
This interval shrinks to zero at $\Tint=A+\tau_2$, and the slope of $\rho_1$ decreases to zero with it.
In the delayed family under the alternative, the gap is already below $0.007$ at $\Tint=84$, and the slope peaks at $\Tint\approx85$, well before $A+\tau_1=96$.

The bottom row shows why the gap arises.
Its panels plot, under the alternative, the ratio of each interim entry to its final counterpart: the variance at $\tau_1$ ($1/f_1$), the covariance, and the variance at $\tau_2$ ($1/f_2$).
All three ratios exceed one and decrease to one as $\Tint$ increases, and the ratio for the variance at $\tau_2$ is the largest.
At $\Tint=36$ in the diminishing family, for example, the analytic ratios are $2.20$, $2.24$ and $2.51$.
Because $\rho_1/\rho_2$ equals the covariance ratio divided by the geometric mean of the two variance ratios, these values give $\rho_1/\rho_2=2.24/(2.20\times2.51)^{1/2}=0.953$.
The simulated ratios agree with the analytic ones within $1\%$, against a Monte Carlo standard error of about $0.6\%$.

The gap matters for the group sequential Dunnett test of Section~\ref{sec:gsd2}, whose interim boundary $b_1$ depends on the interim correlation alone.
For a fixed amount of $\alpha$, a larger correlation lowers $b_1$, so calibrating $b_1$ with $\rho_2$ instead of $\rho_1$ always spends too much $\alpha$ at the interim.
Under the null at $\Tint=54$, the O'Brien--Fleming amount $\alpha_1(f_1)$ is $0.0084$ in the diminishing family and $0.0069$ in the delayed one.
Calibration with $\rho_2$ lowers $b_1$ from $2.548$ to $2.540$ and from $2.582$ to $2.566$, and the interim then spends $0.0086$ and $0.0072$, which is $2\%$ and $5\%$ more than planned.
The relative excess increases as the interim moves towards $\tau_2$, to $4\%$ at $\Tint=\tau_2+12=36$ in the diminishing family and $6\%$ at $\Tint=\tau_2+12=48$ in the delayed family, a time below the start of its simulation grid; calibrating with $\rho_1$ removes it.
Appendix~\ref{app:onerho} shows that this excess barely affects the familywise error rate or the power of the whole test.

\subsection{Approximate working matrix with one correlation}\label{app:onerho}
This part evaluates the one-correlation working matrix of Section~\ref{sec:gsd2}, which sets $\rho_1:=\rho_2$, by its effect on power. 
For the group sequential Dunnett test we calibrate $(b_1,b_2)$ under $H_0$ twice at every interim time of the grid with $\tau_2<\Tint<A+\tau_1$, once with the exact matrix and once with the working matrix, and apply both boundary pairs to the same simulated trials, with Wald statistics from the Greenwood plug-in variances. 
Besides the null and the alternative above, each family has a moderate alternative, $\mathrm{HR}_1=0.7$ in the diminishing and $\mathrm{HR}_2=0.6$ in the delayed family, with power of about $0.81$ and $0.85$. 
For strategies A and B, whose boundaries do not involve $\rho$, we recompute the rejection probabilities of the $60$ scenarios of Study~3 with the working matrix and compare them with the exact calculation and with the simulation.

\begin{figure}[!tp]
    \centering
    \includegraphics[width=\textwidth]{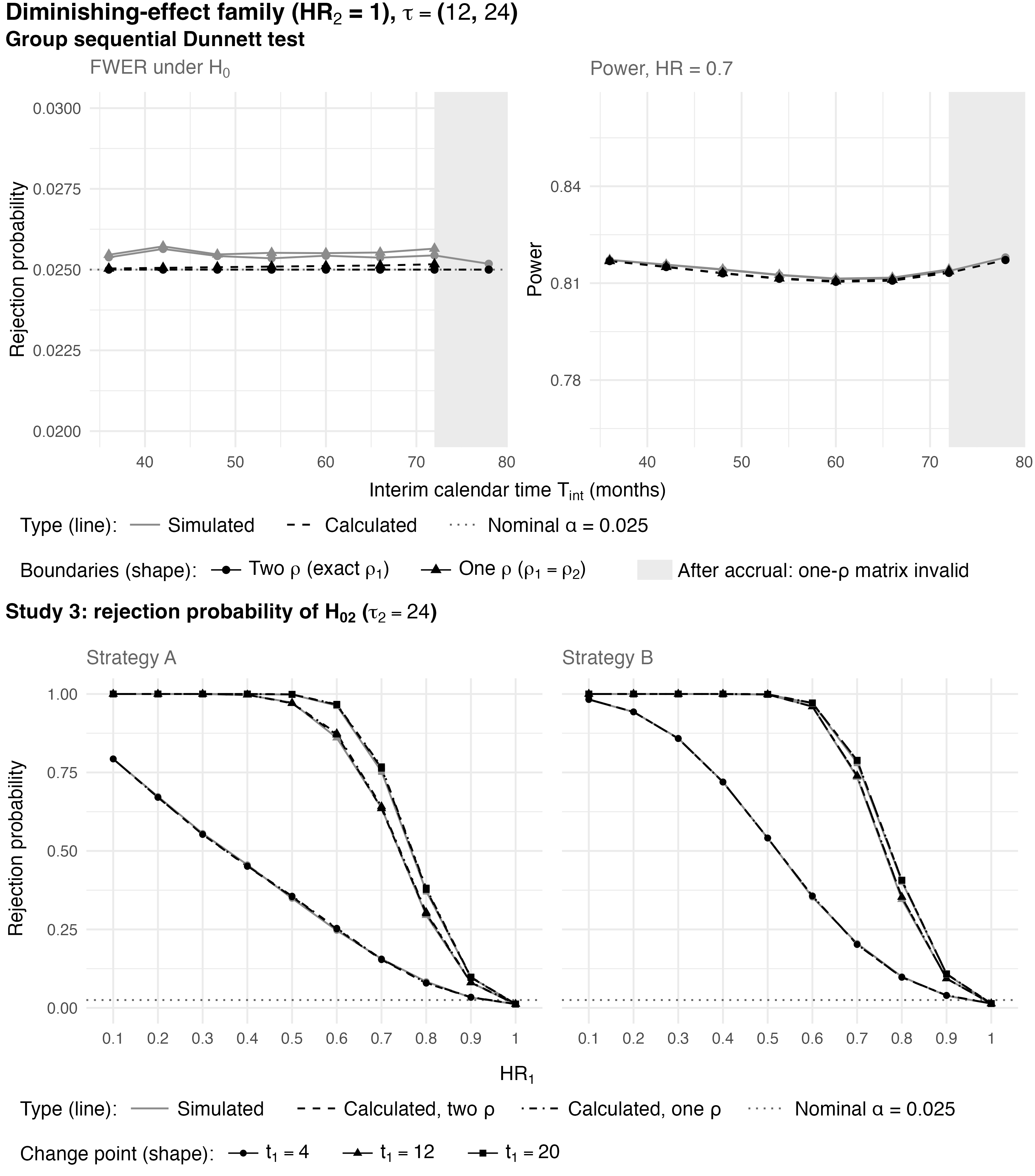}
    \caption{Power with one or two cross-$\tau$ correlations (Appendix~\ref{app:onerho}), diminishing-effect family, $\tau=(12,24)$. Top row: familywise error rate of the group sequential Dunnett test under $H_0$ (left) and its power at the moderate alternative $\mathrm{HR}_1=0.7$ (right), both against the interim time $\Tint$, with boundaries calibrated with the exact $\rho_1$ (circles) or with $\rho_1:=\rho_2$ (triangles), calculated (dashed black) and simulated on the same $10^5$ trials (solid grey). The vertical axes span $\pm0.005$ around $\alpha$ and $\pm0.05$ around the power, the scale on which power is usually read. The shaded band marks interims after the end of accrual, where the one-correlation matrix is not a correlation matrix and only the exact test is shown. Bottom row: probability of rejecting $H_{02}$ under strategies A (left) and B (right) in Study~3, simulated (solid grey) and calculated with two correlations (dashed) and with one (dot-dashed); plotting symbols give $t_1$. The dotted lines mark $\alpha=0.025$.}
    \label{fig:onerho1}
\end{figure}

\begin{figure}[!tp]
    \centering
    \includegraphics[width=\textwidth]{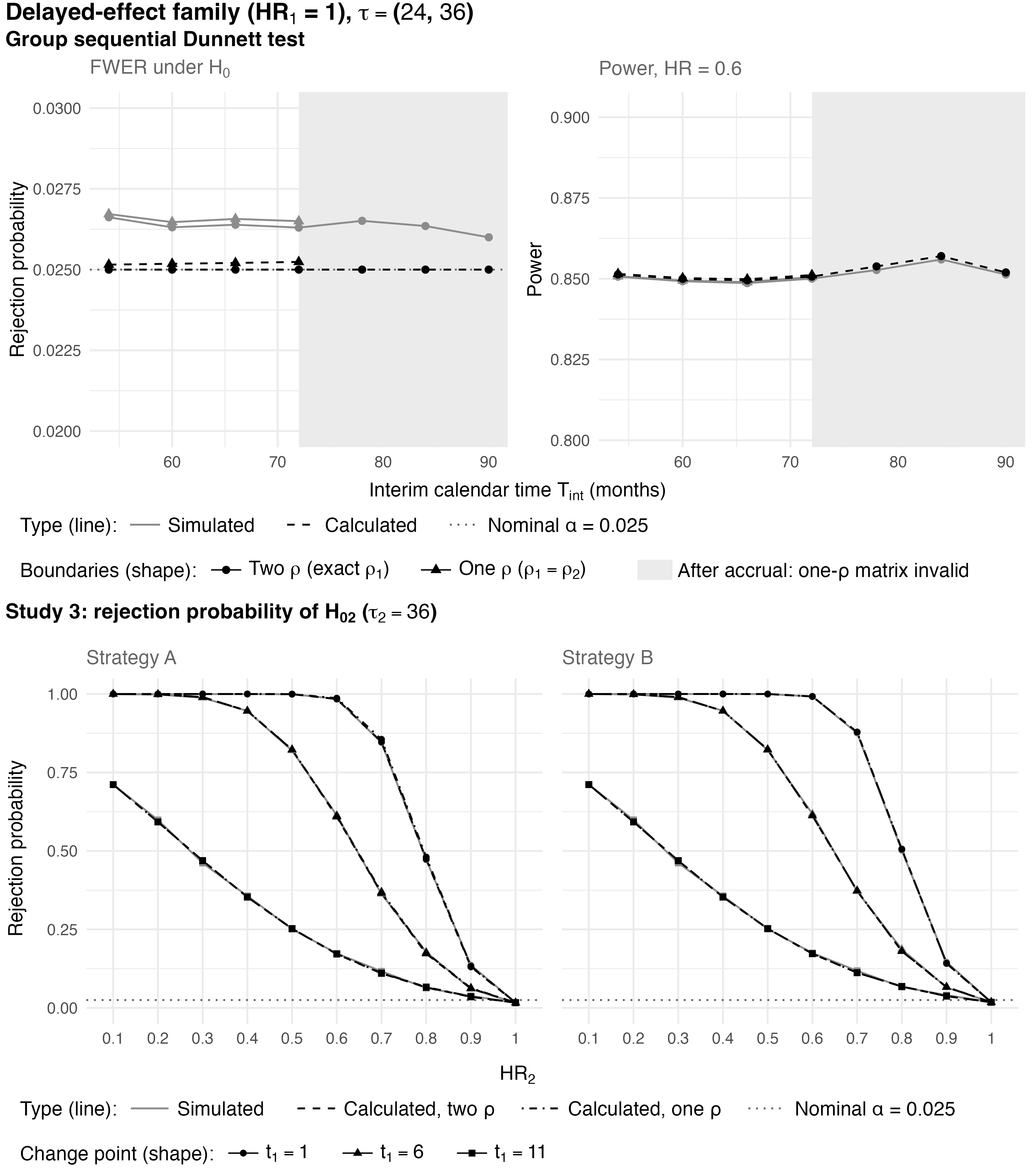}
    \caption{Power with one or two cross-$\tau$ correlations, delayed-effect family, $\tau=(24,36)$, with moderate alternative $\mathrm{HR}_2=0.6$. Layout as in Figure~\ref{fig:onerho1}.}
    \label{fig:onerho2}
\end{figure}

Figures~\ref{fig:onerho1} and~\ref{fig:onerho2} show the results. 
For the Dunnett test the working matrix is a valid correlation matrix at every interim during accrual ($\Tint\le A=72$) and violates \eqref{eq:onerhovalid} at every later grid point ($\Tint=78$ in the diminishing family and $78$--$90$ in the delayed one), where $f_1>0.97$. 
During accrual, the interim of the one-correlation test spends $1.7\%$--$4.6\%$ more $\alpha$ than planned, but $b_2$ nearly compensates, and the calculated familywise error rate is $0.0250$--$0.0252$. 
Its calculated power differs from that of the exact test by less than $0.001$. 
The simulation confirms this: on the same trials, the rejection rates of the two tests differ by less than $0.001$, under $H_0$ and at the alternatives. 
Both tests show the same small finite-sample excess of the Wald-type test under $H_0$ ($0.0254$--$0.0267$, Monte Carlo standard error $0.0005$).
For strategies A and B, the one-correlation calculation changes the rejection probability of $H_{02}$ by less than $0.01$. 
The largest change is for strategy A in the delayed family at $t_1=1$ and $\mathrm{HR}_2=0.7$, where the calculation rises from $0.847$ to $0.856$ against a simulated $0.845$. 
Both calculations stay close to the simulation in every scenario (bottom rows of Figures~\ref{fig:onerho1} and~\ref{fig:onerho2}). 
In the partial-null family the calculated type I error of $H_{02}$ changes by less than $0.001$ under either strategy. 
The analysis-stage procedure of Study~4 and the non-uniform accrual of Study~5 give the same picture: the change is at most $0.010$ for strategy A and below $0.001$ for strategy B. 
It is largest under ramp-up accrual, where the interim carries the least information and $\rho_1$ lies furthest below $\rho_2$.


%---------------------------------------------------------------------
\section{R code}\label{app:code}
The R code is available at \coderepo. 
It implements the PE model, the covariance kernel \eqref{eq:gamma} under the accrual-induced censoring distribution \eqref{eq:Gaccrual}, power and sample size for a fixed design, the Dunnett-type test, O'Brien--Fleming boundaries, and the covariance matrix \eqref{eq:Zdist} of the group sequential statistics. 
The repository also contains the scripts that reproduce the case study of Section~\ref{sec:case} (Table~\ref{tab:case}), the simulation studies of Section~\ref{sec:sim} and the figures.

%=====================================================================
\clearpage
\bibliographystyle{unsrtnat}
\bibliography{refs}

\end{document}